\documentclass[%
10pt,A4paper,twocolumn,aps,prapplied, superscriptaddress,longbibliography, nofootinbib,
 amsmath,amssymb,
]{revtex4-2}
\usepackage{lipsum,etoolbox}
\usepackage{mathtools}
\usepackage{graphicx}
\usepackage{dcolumn}
\usepackage{bm}
\usepackage{xcolor}
\usepackage{siunitx}
\usepackage{booktabs}
\usepackage{array}
\usepackage{calrsfs}
\usepackage{multirow}
\usepackage{makecell}
\usepackage{enumitem}
\usepackage{placeins}
\usepackage{comment}
\usepackage{upgreek}
\usepackage[shortcuts]{extdash}
\usepackage[colorlinks=true, linkcolor=blue, citecolor=black, urlcolor=blue, pdfauthor={Kieran Dalton}, pdftitle={XYZ_Line_PRApplied}]{hyperref}

\newcommand{\qbone}{QB1}
\newcommand{\qbtwo}{QB2}
\newcommand{\qbthree}{QB3}
\DeclareSIUnit{\fluxquantum}{\ensuremath{\Phi_0}}
\DeclareSIUnit{\microfluxPerRtHz}{\ensuremath{\upmu\Phi_0/\sqrt{\mathrm{Hz}}}}

\setlist[itemize]{leftmargin=*}

\begin{document}
\renewcommand{\arraystretch}{1.1}

\preprint{APS/123-QED}

\title{Microwave Drive and Flux Bias of Superconducting Qubits \\ with a Single Line per Qubit}

\author{Kieran~Dalton}
\email{kieran.dalton@phys.ethz.ch}
\author{Nessim~Dridi}
\author{Vivek~Dhande}
\author{Zih-Yang~Chen}
\author{Dante~Colao~Zanuz}
\author{Ilya~Besedin}

\affiliation{Department of Physics, ETH Zurich, CH-8093 Zurich, Switzerland}
\affiliation{Quantum Center, ETH Zurich, CH-8093 Zurich, Switzerland}
\affiliation{ETH Zurich - PSI Quantum Computing Hub, Paul Scherrer Institute, CH-5232 Villigen, Switzerland}

\author{Andreas~Wallraff}

\affiliation{Department of Physics, ETH Zurich, CH-8093 Zurich, Switzerland}
\affiliation{Quantum Center, ETH Zurich, CH-8093 Zurich, Switzerland}
\affiliation{ETH Zurich - PSI Quantum Computing Hub, Paul Scherrer Institute, CH-5232 Villigen, Switzerland}

\begin{abstract}
Scaling superconducting quantum processors requires advances in device design and fabrication, and in delivering control signals to every qubit.
Space and heat load in the cryostat limit the number of control lines, yet flux-tunable transmons usually need two per qubit.
A drive line carries microwave pulses and is strongly attenuated to suppress thermal photons.
A flux line carries the baseband currents that tune the qubit frequency and is only weakly attenuated, since these currents would otherwise dissipate too much heat.
We combine both in one line, which couples to the superconducting quantum interference device (SQUID) of the qubit through a spiral inductor, with a mutual inductance more than ten times larger than in conventional setups, reducing the bias current and heat load.
To protect the qubit from decay into this strongly coupled line, we integrate the spiral inductor into an on-chip low-pass filter and drive the qubit in the stop band of the filter.
We tune and control the qubit over its full frequency range and achieve single-qubit gate errors of $6\times10^{-4}$, coherence and flux noise comparable to conventionally wired qubits, and DC flux crosstalk below $3\times10^{-4}$.
The approach reduces the number of control lines per flux-tunable qubit from two to one while suppressing flux crosstalk and thermal noise from room temperature at the qubit frequency, using existing electronics, wiring and fabrication processes.

\end{abstract}

\date{\today}

\maketitle

\section{Introduction} \label{sec:intro}

Quantum algorithms that promise advantage over classical ones need many more qubits with lower error rates than current superconducting quantum devices provide \cite{Preskill2025}.
Reaching such error rates may require quantum error correction, increasing the required number of qubits further \cite{Fowler2012, Terhal2015, Gidney2025b}.
In current architectures, each qubit receives its control signals, generated at room temperature, through dedicated lines in the cryostat \cite{Bravyi2022a}.
These lines are coaxial cables or flexible ribbons \cite{Tuckerman2016, Tian2025} fitted with attenuators and filters that suppress thermal noise and condition the signals.
The heat these components dissipate and conduct must be compatible with the cooling power available at each temperature stage of the cryostat \cite{Krinner2019}, a constraint which tightens as the number of lines grows.

Approaches to resolve this control bottleneck include generating the control signals at cryogenic temperatures, increasing the density of the wiring \cite{Reilly2015, Tuckerman2016, Monarkha2024, Tian2025}, and controlling the qubits optically \cite{Lecocq2021a, Qiu2022a, Warner2025, Pan2025, Li2026n}.
Cryogenic control signals have been generated with single-flux-quantum \cite{McDermott2014, McDermott2018, Jordan2026} and adiabatic quantum-flux-parametron \cite{Chen2019k, Takeuchi2024} logic, and with cryogenic CMOS electronics \cite{Potocnik2021, Xue2021a, Fallik2026}.
Alternatively, a single line may carry several control signals using multiplexing, either in time, at the cost of an overhead in circuit duration \cite{Richter2026a}, or in frequency \cite{Heinsoo2018, Manenti2021, Shi2023a, Mitarai2026}.
Frequency multiplexing is compatible with existing room-temperature control electronics, cryostat wiring technology and device fabrication processes, but the signals sharing a line must then share its signal conditioning.

\begin{figure*}[t!]
    \includegraphics[width=\textwidth]{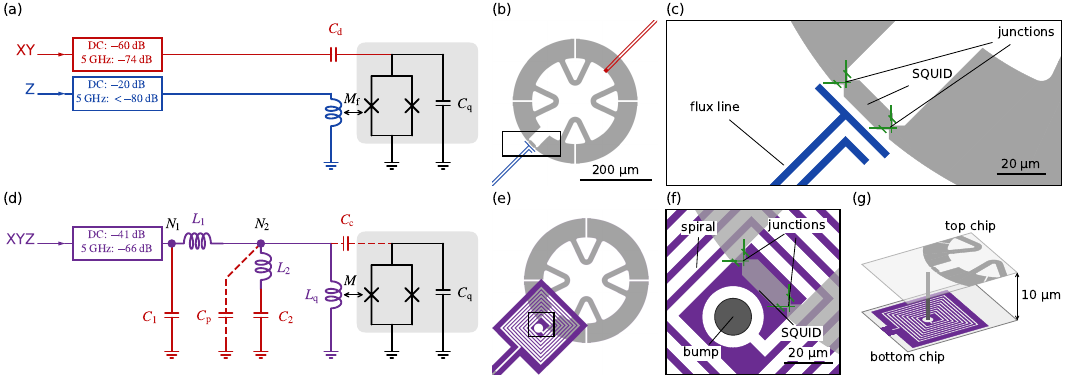}
    \caption{\label{fig:fig1}
    (a) Circuit of a flux-tunable transmon (gray box), a SQUID shunted by the capacitance $C_\mathrm{q}$, with separate control lines: a drive line (XY, red) coupled to the qubit island through the capacitance $C_\mathrm{d}$, and a flux line (Z, blue) coupled to the SQUID loop through the mutual inductance $M_\mathrm{f}$. Boxes give the attenuation of each line through the cryostat at DC (upper value) and at \SI{5}{\GHz} (lower value), for the configuration of Ref.~\onlinecite{Krinner2019}, see App.~\ref{app:attenuation}.
    (b) Design of such a qubit, with the drive line (upper right) on the opposite chip of a flip-chip stack and the flux line (lower left) ending next to the SQUID. Here and in panels (c) and (e)--(g), the qubit and the lines are drawn as the etched gaps in the niobium films. The scale bar is shared with (e).
    (c) Close-up of the region boxed in (b): the flux line ends next to the SQUID, whose two Josephson junctions and their bandages are drawn in green.
    (d) Circuit of the XYZ line (purple), with its measured attenuation through the cryostat, as in (a): an on-chip low-pass filter of inductors (purple) and capacitors (red) with nodes $N_1$ and $N_2$, terminated by the spiral inductor $L_\mathrm{q}$, which couples to the SQUID through $M$. The dashed branches are stray capacitances: $C_\mathrm{p}$ of $L_2$ to ground, and $C_\mathrm{c}$ of $L_\mathrm{q}$ to the qubit island. The qubit readout circuit is omitted, see App.~\ref{app:design}.
    (e) Rendering of the qubit of this work, with the spiral inductor of its XYZ line (purple) on the opposite chip, beneath the qubit island and SQUID.
    (f) Close-up of the region boxed in (e), at the scale of (c): the SQUID on the qubit chip and, seen through it, the spiral inductor on the carrier chip. An indium bump (dark gray) connects the center of the spiral to the ground plane of the qubit chip.
    (g) The two chips around the SQUID, drawn apart and not to scale: the qubit (gray) on the qubit chip (top) and the spiral inductor (purple) on the carrier chip (bottom), \SI{10}{\micro\meter} below, joined by the bump.
    }
\end{figure*}

In the most common control-wiring implementation, a flux-tunable transmon qubit \cite{Koch2007} is addressed by two control lines \cite{Barends2013, Krantz2019}, see Fig.~\ref{fig:fig1}(a), each consisting of a line through the cryostat and a line on the chip.
Microwave pulses at the qubit transition frequency, typically a few gigahertz, are applied through the drive line, which couples capacitively to the qubit island.
They rotate the qubit state about axes in the equatorial plane of the Bloch sphere, hence XY control.
The flux line couples inductively to the loop of the superconducting quantum interference device (SQUID) of the qubit.
Currents through this line thread flux through the loop and set the qubit frequency (Z control, since detuning the qubit rotates its state about the $z$ axis).
A DC current biases the qubit, and pulses of up to a few hundred megahertz of bandwidth detune it temporarily for two-qubit gates \cite{DiCarlo2009, Barends2014, Negirneac2021} or readout \cite{Swiadek2024}.
These lines are usually separate from room temperature to the qubit \cite{Barends2014, Krinner2022} and are conditioned differently \cite{Krinner2019}.
A drive line is strongly attenuated, typically by around \SI{60}{\dB}, so that the thermal photon flux reaching the qubit is negligible, whereas a flux line is attenuated by only \SIrange{10}{20}{\dB}, since at drive-line attenuation the currents required for flux control would dissipate more heat than the cryostat can remove \cite{Krinner2019}.
Flux lines often use low-pass filters to suppress high-frequency noise, which would otherwise limit the qubit coherence \cite{Krantz2019, Krinner2022}.
A single line carrying both signals must therefore deliver the flux bias with little dissipation, yet strongly attenuate thermal noise at the qubit frequency, as a drive line does.

One form of frequency multiplexing involves combining low-frequency flux-control signals and high-frequency qubit drive signals in bands several gigahertz apart in a single on-chip line, an XYZ line.
Combined at the base stage of the cryostat, the two signals still reach that stage through separate lines with different attenuation \cite{Arute2019, Manenti2021, Wu2021c}.
Combined at room temperature, they share one line through the cryostat, which must then be attenuated less than a drive line to limit the heat dissipated by the flux bias.
This is the case, for example, in the multi-qubit processors of Refs.~\onlinecite{Karamlou2024, Tao2024, Gao2025}, which drive and tune each qubit through a single control line.
Even with this low attenuation, Ref.~\onlinecite{Karamlou2024} reports that, with an average mutual inductance of \SI{1.15}{\pico\henry} between line and SQUID, the bias currents of its 16 qubits dissipate about \SI{500}{\micro\watt} at the mixing chamber stage, heating it, and that the resulting thermal population of the qubits limits their state preparation.
Here, we combine the flux and drive signals at room temperature but attenuate the shared line through the cryostat by \SI{41}{\dB} at DC and \SI{66}{\dB} at a typical qubit frequency of \SI{5}{\GHz}, as for a standard drive line.
On the chip, this is enabled by a spiral inductor with strong inductive coupling to the SQUID for flux signals, reducing the necessary bias currents.
At the qubit frequency, this spiral inductor alone would couple the line to the qubit much more strongly than a drive line, so it terminates an on-chip low-pass filter, which reflects signals in this frequency band and reduces qubit decay into the line.
The filter and spiral thus act together as the coupling element of the line, with a total coupling at the qubit frequency similar to that of a drive line.

\section{XYZ line design} \label{sec:design}

\begin{figure}[t!]
    \includegraphics{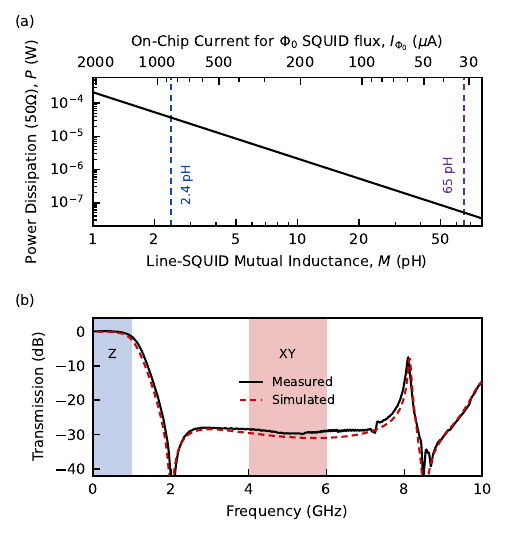}
    \caption{\label{fig:fig2}
    (a) Power dissipated in \SI{50}{\ohm} (black line) by the current biasing the SQUID with one flux quantum (top axis) as a function of the mutual inductance $M$ between line and SQUID. Dashed lines mark the simulated mutual inductance of a conventional flux line (blue) and the XYZ line of this work (purple).
    (b) Measured (black) and simulated (red) transmission of one of three filters of the test device at \SI{4}{\K}, corrected for cable loss. Shading marks the frequency bands for flux (Z, blue) and drive (XY, red) control.}
\end{figure}

To tune the qubit over its full frequency range, the line must thread a flux of the order of one flux quantum $\Phi_0$ through the qubit SQUID with a current that dissipates little heat.
This heat is dissipated in the intentionally resistive elements of the control line, the attenuators and filters, and in its unintentional resistive elements, such as the residual resistance of stainless-steel coaxial cables and filters, and contact resistances at connectors and wire bonds.
In Ref.~\onlinecite{Krinner2019}, this residual resistance was measured as \SI{0.15}{\ohm} at the mixing chamber stage of the cryostat and \SI{0.42}{\ohm} at the cold plate stage.
With a mutual inductance $M$ between line and SQUID, a given flux requires a current $I\propto1/M$, which dissipates a power $I^2R\propto1/M^2$ in the resistance $R$ of the attenuators of the line.
We make $M$ large with a spiral inductor directly beneath the SQUID, on the carrier chip of a flip-chip device \cite{Rosenberg2017, Foxen2018}, opposite the qubit chip, with a qubit design similar to that of Refs.~\onlinecite{Dalton2025, Norris2026}.
Whereas a conventional on-chip flux line, as in early flux-qubit devices \cite{Plourde2005} and in current multi-qubit processors such as that of Ref.~\onlinecite{Krinner2022}, passes the SQUID along a single short segment, see Figs.~\ref{fig:fig1}(b) and \ref{fig:fig1}(c), the spiral inductor winds several turns beneath it, see Figs.~\ref{fig:fig1}(e)--\ref{fig:fig1}(g).
Its simulated $M = \SI{65}{\pico\henry}$ exceeds the \SIrange{0.4}{5}{\pico\henry} of conventional flux lines in works that state this value \cite{Niu2024a, Greco2026a}, for instance the \SI{0.7}{\pico\henry} in the flip-chip processor of Ref.~\onlinecite{Kosen2024} and the \SIrange{0.5}{1.2}{\pico\henry} of the XYZ lines of Refs.~\onlinecite{Manenti2021, Karamlou2024}.
We compare with a conventional flux line with $M = \SI{2.4}{\pico\henry}$, the value we simulate for the flux line in the 3D-integrated device of Ref.~\onlinecite{Dalton2025}, whose design is similar to that of Ref.~\onlinecite{Krinner2022}.
Relative to it, the XYZ line reduces the power dissipated in biasing the SQUID with $\Phi_0$ by nearly three orders of magnitude, see Fig.~\ref{fig:fig2}(a), where we take $R = \SI{50}{\ohm}$, the order of magnitude of the resistance of the cryostat attenuators.

The spiral inductor couples strongly to the qubit at its transition frequency, both inductively through the SQUID and capacitively through the qubit island above it, see $C_\mathrm{c}$ in Fig.~\ref{fig:fig1}(d).
This coupling is a decay channel from the qubit into the control line, which would limit the qubit lifetime $T_1$.
For our qubit parameters, see App.~\ref{app:design}, a spiral inductor fed directly by a \SI{50}{\ohm} line would limit $T_1$ to a simulated value of around \SI{1}{\micro\second}.
To suppress this decay channel, we incorporate the spiral inductor into an on-chip low-pass filter in the control line, as one of the circuit elements of the filter, and drive the qubit through the stop band of this filter.

\section{On-chip filter} \label{sec:filter}

On-chip filters are an established approach to reduce radiative qubit decay, both into readout lines and into control lines.
For readout lines, they are known as Purcell filters and range from individual filters for each qubit \cite{Heinsoo2018, Spring2025} to broadband filters shared by several qubits \cite{Park2023a, Smitham2025, Luo2026a, Liao2026c}.
For control lines, they can be used to allow a strongly coupled drive line to drive a qubit quickly while protecting it from decay \cite{Sah2024}.
Using an on-chip low-pass filter close to the qubit ensures that there are no resonant or near-resonant modes at the qubit frequency in the line between the filter and qubit.
We have designed a filter with three properties:
(i) a flat pass band for the flux signals, so that DC bias currents and low-frequency flux pulses are undistorted;
(ii) a stop band flat over the range of transition frequencies to which the qubit can be tuned, so that the drive amplitude varies little with qubit frequency; and
(iii) a stop-band transmission that balances protection of the qubit from decay into the line against drive power.
An inverse Chebyshev low-pass filter \cite{Pozar2012} with an appropriate choice of parameters has these properties.
For our qubit, we target a pass band up to \SI{1}{\GHz}, a stop band flat to within \SI{3}{\dB} between \SI{4}{\GHz} and \SI{6}{\GHz}, and a stop-band transmission of \SI{-30}{\dB}, which raises the simulated $T_1$ limit of the qubit coupled to the line above \SI{140}{\micro\second} across the tuning range while still allowing single-qubit gate pulses of \SI{48}{\nano\second} total duration through \SI{60}{\dB} of line attenuation.
The filter consists of a shunt capacitor $C_1 = \SI{2.1}{\pico\farad}$, a series inductor $L_1 = \SI{6.6}{\nano\henry}$, a shunt branch of $L_2 = \SI{1.6}{\nano\henry}$ in series with $C_2 = \SI{3.4}{\pico\farad}$, and the spiral inductor $L_\mathrm{q} = \SI{4.6}{\nano\henry}$ to ground (target values), see Fig.~\ref{fig:fig1}(d).

\begin{figure}[t!]
    \includegraphics[width=\columnwidth]{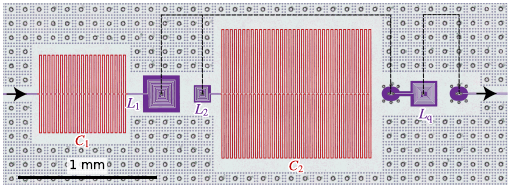}
    \caption{\label{fig:micrograph}
    False-colored micrograph of the carrier-chip portion of one filter of the test device, prior to flip-chip bonding, with its capacitors in red and its inductors and wiring in purple, as in Fig.~\ref{fig:fig1}(d). Black dashed lines indicate its connections on the opposite chip and black arrows its ports. Here $L_\mathrm{q}$ ends in an output port rather than at ground.
    }
\end{figure}

Each component was simulated and targeted individually using finite-element methods.
All filter elements are integrated on the carrier chip, together with the spiral inductor, and only the connections to the centers of the spiral inductors run on the qubit chip, connected through indium bumps, see Fig.~\ref{fig:micrograph}.
Since the qubits of our devices are located on the qubit chip, using the carrier chip for the filter minimizes unintentional capacitance between the filter elements and the qubit island.

To test the filter independently of the qubit, we fabricated a device with three nominally identical filters, whose spiral inductors terminate in an output line rather than at ground, so that the response can be measured in transmission.
At \SI{4}{\K}, corrected for cable loss, the filters show an insertion loss below \SI{1.6}{\dB} up to \SI{1}{\GHz} and a stop-band transmission of \SI{-29.2}{\dB}, varying by at most \SI{1.5}{\dB} between \SI{4}{\GHz} and \SI{6}{\GHz}, see Fig.~\ref{fig:fig2}(b).
The three filters agree with each other to within \SI{0.2}{\dB} in the pass band and \SI{1.2}{\dB} in the stop band, and with the full finite-element simulation to within \SI{1.0}{\dB} and \SI{2.6}{\dB}, respectively.
Above \SI{8}{\GHz} the transmission rises to \SI{-7.5}{\dB}, mediated by a resonant mode formed by the spiral inductor $L_2$ and its parasitic capacitance to ground $C_\mathrm{p}$.
A qubit or readout resonator close to this mode would decay into the line.
By adjusting the geometry of the spiral inductor, we therefore tune this mode's frequency above all qubit and readout-resonator frequencies, but sufficiently close to the qubit band such that it helps flatten the stop band of the filter.

\section{Qubit device} \label{sec:device}

To test the XYZ lines in operation, we fabricated a three-qubit 3D-integrated device with one such line per qubit, see App.~\ref{app:design}.
All three qubits can be frequency-tuned and driven through their XYZ lines.
We characterize the central qubit, \qbtwo{}, in detail and use a neighboring qubit, \qbthree{}, for the crosstalk measurements.
The fabrication process and the measurement setup are discussed in Apps.~\ref{app:fabrication} and \ref{app:setup}.

Following Ref.~\onlinecite{Krinner2019}, we choose the attenuation of the line such that the thermal photon number of room-temperature radiation, about \num{1250} at \SI{5}{\GHz}, is reduced to the order of \num{e-3}, requiring around \SI{60}{\dB}.
We divide this attenuation into two fixed \SI{20}{\dB} attenuators at the \SI{4}{K} and \SI{100}{mK} stages of the cryostat, and one custom-built IR filter based on Eccosorb CR-124 absorber material at the \SI{15}{mK} stage, with an attenuation of \SI{11.3}{\dB} at \SI{5}{\GHz}, measured at \SI{4}{K}.
The total attenuation of the line from the input of the cryostat to the sample, measured with a vector network analyzer at room temperature and with the contribution of the Eccosorb filter replaced by its value at \SI{4}{K}, is \SI{66}{\dB} at \SI{5}{\GHz}, see App.~\ref{app:attenuation}.
We measure a residual excited-state population of \SI{3.86(19)}{\percent} at \SI{4.30}{\GHz}, an effective temperature of \SI{64}{\milli\kelvin}, comparable to that of qubits with similar frequencies in devices with two control lines per qubit \cite{Negirneac2021, Zhou2021, Krinner2022}.
From the thermal photon number of the line and the decay rate of the qubit into it, we estimate that the line accounts for at most a fifth of this population, see App.~\ref{app:attenuation}.

\begin{figure}[t!]
    \includegraphics{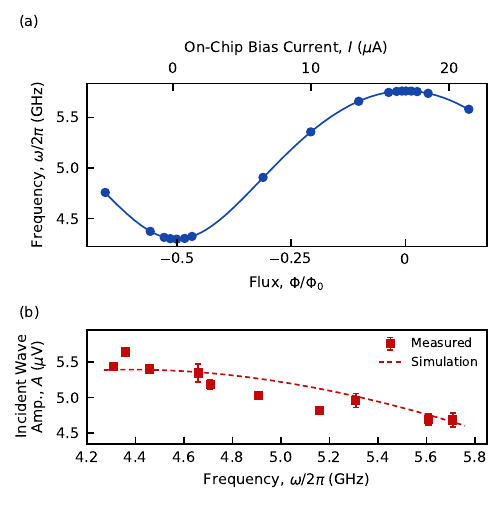}
    \caption{\label{fig:fig3}
    (a) Qubit frequency (blue circles) as a function of the flux $\Phi$ through the SQUID (bottom axis), and of the on-chip DC bias current (top axis), with a fit to the transmon flux dispersion (blue line). Because of a static flux offset, the qubit happens to lie within \SI{0.01}{\fluxquantum} of its lower flux-insensitive point at zero current, see App.~\ref{app:control}.
    (b) Peak amplitude of the envelope of the wave incident on the chip for a $\pi$ pulse of fixed duration (red squares) as a function of qubit frequency, and the simulated dependence, scaled to the data (red dashed line).
    }
\end{figure}

We tune the qubit frequency with DC currents through the pass band of the filter, measuring the frequency with Ramsey sequences over its full tuning range of \SIrange{4.30}{5.76}{\GHz}, see Fig.~\ref{fig:fig3}(a).
The flux period gives $M = \SI{62.6}{\pico\henry}$, in agreement with the simulated value, so that one flux quantum requires \SI{33}{\micro\ampere} on chip, 26 times less current than for a conventional flux line.
This is what allows the line to carry \SI{20}{\dB} more attenuation without significant heating, see App.~\ref{app:control}.

For flux-pulse control, we use the qubit to characterize the response of the control line and compensate for the distortions of the baseband signals in the signal chain \cite{Rol2019, Rol2020, Hellings2025}.
Since the XYZ line shares the room-temperature signal chain of a conventional flux line, in particular the bias-T, we expect this flux-pulse distortion compensation to function in the same way.
With predistortion filters calibrated by the methods of Ref.~\onlinecite{Hellings2025}, a \SI{100}{\nano\second} pulse detuning the qubit by \SI{633}{\mega\hertz} has root-mean-square frequency deviations within \SI{0.36}{\percent} of the excursion, and within \SI{0.13}{\percent} averaged over \SI{10}{\nano\second}, see App.~\ref{app:control}.
This is comparable to the \SI{0.1}{\percent} reported for a conventional flux line \cite{Hellings2025}, so the XYZ line is compatible with these flux pulses.

To test whether the line drives the qubit through the stop band of the filter without frequency-localized features, we calibrate microwave $\pi$ pulses across the tuning range and refer their amplitude to the chip as the peak amplitude of the envelope of the incident wave, see Fig.~\ref{fig:fig3}(b) and App.~\ref{app:control}.
Between \SI{4.31}{\GHz} and \SI{5.71}{\GHz} the amplitude falls by \SI{14}{\percent}, the same change as for the simulated coupling of the line to the qubit.
The line shows no resonances in the drive band, and the qubit can be driven with a similar drive power at all achievable qubit frequencies.

To assess how well the \SI{-30}{\dB} stop band of the filter suppresses decay into the line, we measure $T_1$, $T_2^*$ and $T_{2\mathrm{e}}$ repeatedly at the minimum and maximum qubit transition frequencies, see App.~\ref{app:coherence}.
We obtain median values of $T_1 = \SI{47.4}{\micro\second}$, $T_2^* = \SI{53.0}{\micro\second}$ and $T_{2\mathrm{e}} = \SI{78.1}{\micro\second}$ for the former and $T_1 = \SI{33.5}{\micro\second}$, $T_2^* = \SI{36.1}{\micro\second}$ and $T_{2\mathrm{e}} = \SI{50.9}{\micro\second}$ for the latter.
A circuit simulation of the qubit coupled to the filtered line gives $T_1$ limits of \SI{268}{\micro\second} and \SI{145}{\micro\second} for these two qubit frequencies.
The median $T_1$ is comparable to that of flux-tunable transmons with separate drive and flux lines on 3D-integrated devices made in the same process \cite{Norris2026}, so decay into the strongly coupled line is not the dominant loss.
It also lies within the range reported for planar \cite{Krinner2022, Besedin2026} and other 3D-integrated devices \cite{Kosen2022, Karamlou2024, Field2024, Acharya2025}.

\begin{figure}[t!]
    \includegraphics{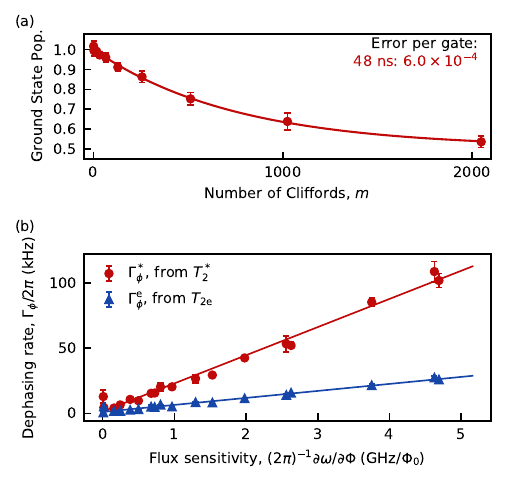}
    \caption{\label{fig:fig4}
    (a) Ground-state population (red circles), corrected for readout errors, as a function of the number of Cliffords $m$ in randomized benchmarking sequences of single-qubit gates using \SI{48}{\nano\second} pulses, with the average error per gate extracted from the fit (red line). Error bars are the standard deviation over the randomized sequences.
    (b) Pure dephasing rates $\Gamma_\phi/2\pi$ from Gaussian fits of the Ramsey (red circles) and echo (blue triangles) decays as a function of the flux sensitivity of the qubit, with fits linear in the flux sensitivity (lines). Error bars are the standard errors over repeated measurements at each bias point.
    }
\end{figure}

Given this coherence, we expect single-qubit gate errors comparable to those of qubits with two control lines.
Using randomized benchmarking \cite{Knill2008, Magesan2011} of DRAG pulses \cite{Motzoi2009} of \SI{48}{\nano\second} total duration, with the qubit idling at its minimum frequency, we measure an average error per gate of \num{6.0(4)e-4}, see Fig.~\ref{fig:fig4}(a) and App.~\ref{app:control}.
The error lies between the \num{5.0e-4} and \num{7.4e-4} of the 3D-integrated device of Ref.~\onlinecite{Norris2026}, and is comparable to those of other flux-tunable transmon devices with separate drive lines \cite{Barends2014, Krinner2022, Lazar2023, Acharya2023}.

The typical flux noise affecting transmon qubits is the $1/f$ noise intrinsic to their SQUIDs, which is believed to arise from spins at the surfaces of the superconductor \cite{Sendelbach2008, Braumueller2020}.
In the case of a strongly coupled flux line, additional flux noise may couple to the qubit through current noise propagating down the XYZ line.
Fitting the Ramsey and echo decays measured across the tuning range, see App.~\ref{app:coherence}, with the Gaussian decays that $1/f$ flux noise produces \cite{Ithier2005, Bylander2011}, we find pure dephasing rates $\Gamma_\phi$ that grow linearly with the flux sensitivity $\partial\omega/\partial\Phi$ of the qubit, see Fig.~\ref{fig:fig4}(b) and App.~\ref{app:fluxnoise}.
The slopes give the amplitude $\sqrt{A_\Phi}$ of the flux noise spectral density $A_\Phi/|f|$ at \SI{1}{\hertz}: \qty{6.9(2)}{\microfluxPerRtHz} from Ramsey and \qty{6.4(2)}{\microfluxPerRtHz} from Hahn echo measurements, consistent with each other, as expected for $1/f$ noise.
The slopes differ nonetheless, since Ramsey sequences, unlike echo sequences, are also sensitive to the slow components of the noise \cite{Ithier2005}, see App.~\ref{app:fluxnoise}.
The 3D-integrated device of Ref.~\onlinecite{Norris2026} has the same SQUID geometry, fabrication process and cryostat (including shielding configuration) as our device, but has conventional, weakly coupled flux lines.
It gives \qty{9.2(5)}{\microfluxPerRtHz} from Ramsey measurements and \qty{7.5(3)}{\microfluxPerRtHz} from Hahn echo measurements, see App.~\ref{app:fluxnoise}, so the strong coupling of the XYZ line adds no measurable flux noise.
Both devices lie above the \qtyrange{1.2}{4.3}{\microfluxPerRtHz} reported for flux-tunable transmons and flux qubits elsewhere \cite{Bylander2011, Hutchings2017, Braumueller2020, Sung2021a, Marxer2022, An2025a}.
This amplitude depends on the SQUID geometry \cite{Braumueller2020} and on the film surfaces \cite{Sendelbach2008}, which both devices share, so the difference is not due to the XYZ line.
The Johnson noise of the attenuators of the line, a white flux noise of \qty{0.013}{\microfluxPerRtHz} at the SQUID, would alone limit the dephasing time to \SI{28}{\micro\second} at our largest flux sensitivity, where we measure \SI{6.2}{\micro\second} with an echo sequence, see App.~\ref{app:fluxnoise}. Thus, this white noise is not the dominant source of flux noise.

Because of its large mutual inductance, the XYZ line needs less current for flux control, so that less return current flows through the device.
We therefore expect it to also reduce flux crosstalk, the frequency change of a qubit in response to a current on the flux line of another qubit, relative to that from its own line.
On \qbtwo{} and \qbthree{}, \SI{2.3}{\milli\meter} apart, we measure \num{2.69(26)e-4} for \qbtwo{} responding to a current on the line of \qbthree{} and \num{7.5(7)e-5} for the reverse, see App.~\ref{app:crosstalk}, well below the \num{2e-3} to \num{7e-2} typical of devices with conventional flux lines \cite{Abrams2019, Chu2022a, Barrett2023, Niu2024a}, and below the average of \num{5e-4} of a flip-chip processor whose flux lines are shielded by aluminum ``tunnel'' structures \cite{Kosen2024}.
Pulsed flux crosstalk, measured with net-zero flux pulses, is below \num{9.6e-6} with \SI{95}{\percent} confidence, more than an order of magnitude below the medians of the crosstalk matrices reported for shorter flux pulses on planar \cite{Krinner2022} and flip-chip \cite{Barrett2023} devices.
In contrast to flux crosstalk, microwave drive crosstalk may be higher for the XYZ line than for standard drive lines, since the on-chip filter extends the part of the line carrying the drive over a larger area, which couples capacitively to neighboring qubits.
We quantify it as the power ratio of the Rabi rates of a qubit driven through the line of its neighbor and of the neighbor driven through its own line, both referred to the amplitude of the wave incident on the chip to remove the frequency dependence of the attenuation in the cryostat.
We obtain \SI{-44.8(9)}{\decibel} for \qbtwo{} driven through the line of \qbthree{} and \SI{-46.5(9)}{\decibel} for the reverse, see App.~\ref{app:crosstalk}, below the \SI{-37(4)}{\decibel} reported for the processor of Ref.~\onlinecite{Kosen2024}, whose drive lines are also shielded by the tunnel structures.
This indicates that positioning the filter elements on the carrier chip minimizes the capacitance to the qubits on the other chip sufficiently.

\section{Conclusion and outlook} \label{sec:conclusion}

We have demonstrated full control of a flux-tunable transmon qubit through a single line from room temperature to the qubit, dissipatively attenuated in the cryostat at the qubit frequency comparably to a drive line.
Two elements make this possible.
The spiral inductor couples the line to the SQUID with a large mutual inductance, which reduces the current, and so the power, needed for flux control, so that the line can carry more attenuation than a conventional flux line \cite{Krinner2019} or other XYZ lines discussed in the literature \cite{Karamlou2024, Tao2024, Gao2025}.
The on-chip filter terminated by the spiral inductor in addition reflects signals in the qubit frequency band, so that the filter and the spiral inductor together couple the line to the qubit about as strongly as a conventional drive line, protecting the qubit from decay into the line.
This stop-band transmission is flat around the qubit frequency, allowing microwave-frequency qubit driving through it.
Controlled only through this line, the qubit shows gate errors, coherence and flux noise comparable to those of qubits with separate lines, and lower flux crosstalk.
The line needs no new room-temperature electronics, cryostat wiring or fabrication steps, so it can replace the separate drive and flux lines of flux-tunable qubits in 3D-integrated processors, reducing the required number of control lines per qubit from two to one.
Natural extensions include a more compact filter and the application of on-chip filters to other control signals.
For example, flux-tunable couplers, which need no drive, could use similar lines with fewer constraints on the filter.
Frequency-division multiplexing of several qubits on one line \cite{Mitarai2026, Li2026y} would reduce the number of lines below one per qubit.

\section*{Acknowledgments}

We thank Jean-Claude Besse for providing helpful feedback on the manuscript.

The authors acknowledge financial support by the Swiss State Secretariat for Education, Research and Innovation under contract number UeM019-11, by ETH Zurich, and by the Office of the Director of National Intelligence (ODNI), Intelligence Advanced Research Projects Activity (IARPA), and in partnership with the Army Research Office (ARO) via the ELQ Program under contract W911NF-23-2-0212. The views and conclusions contained herein are those of the authors and should not be interpreted as necessarily representing the official policies, either expressed or implied, of ODNI, IARPA, ARO, or the U.S. Government. The U.S. Government is authorized to reproduce and distribute reprints for governmental purposes notwithstanding any copyright annotation therein.

\section*{Author contributions}
K.\,D. and I.\,B. planned the experiments.
K.\,D., V.\,D., and I.\,B. designed the device.
K.\,D., Z.\,-Y.\,C., and D.\,C.\,Z. fabricated the device.
N.\,D. measured the device with assistance from K.\,D. and I.\,B.
K.\,D. wrote the manuscript with input from all authors.
A.\,W. supervised the project.

\section*{Conflicts of Interest}
The authors declare no conflicts of interest.

\appendix
\renewcommand{\thesubsection}{\thesection\arabic{subsection}}
\makeatletter
\renewcommand{\p@subsection}{}
\makeatother

\section{Device Design} \label{app:design}

\begin{table}[b]
\centering
\caption{\label{tab:device_params}Parameters of the two characterized qubits of the XYZ-line device.}
\begin{tabular}{@{}l@{\hspace{2em}}l@{\hspace{3em}}l@{}}
\toprule
\textbf{Parameter} & \textbf{\qbtwo{}} & \textbf{\qbthree{}} \\
\midrule
Readout frequency, $f_\mathrm{RO}$ (GHz)               & 6.94             & 7.36             \\
Maximum qubit frequency, $f_{ge,\mathrm{max}}$ (GHz)   & 5.76             & 6.11             \\
Minimum qubit frequency, $f_{ge,\mathrm{min}}$ (GHz)   & 4.30             & 4.65             \\
Anharmonicity, $\alpha/2\pi$ (MHz)                     & \llap{$-$}174    & \llap{$-$}163    \\
Charging energy, $E_C/h$ (MHz)                         & 163              & 153              \\
Josephson energy, $E_{J,\mathrm{max}}/h$ (GHz)         & 26.9             & 32.1             \\
SQUID asymmetry, $d$                                   & 0.56             & 0.58             \\
\bottomrule
\end{tabular}
\end{table}

\begin{figure}[t]
    \includegraphics[width=\columnwidth]{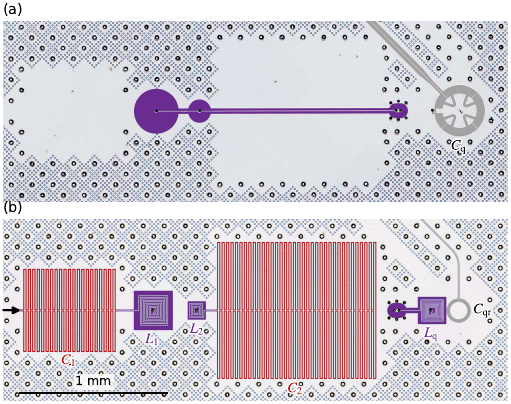}
    \caption{\label{fig:app_micrograph_with_qubit}
    False-colored micrographs of (a) the qubit chip, with the qubit, and (b) the carrier chip, with the filter of its XYZ line, prior to flip-chip bonding, aligned as the two chips face each other in the device. The filter is colored as in Fig.~\ref{fig:micrograph}, and the arrow marks the input of the line. On the qubit chip, CPW lines (purple) connect the centers of $L_1$ and $L_2$ to $L_\mathrm{q}$ through indium bumps. The qubit (gray), of capacitance $C_\mathrm{q}$, couples to its readout resonator (gray) through $C_\mathrm{qr}$.
    }
\end{figure}

This appendix describes the layout of the qubit device and the parameters of its qubits.
The device has three flux-tunable transmons on the qubit chip, flip-chip bonded to a carrier chip with the XYZ line of each qubit, including its integrated filter, see Fig.~\ref{fig:app_micrograph_with_qubit}.
The qubits, their readout circuitry and the coupling between neighboring qubits follow the design of the six-qubit device of Ref.~\onlinecite{Dalton2025}, whose qubits have separate drive and flux lines.
All three qubits were operational; we characterize two neighboring qubits, \qbtwo{} and \qbthree{}, whose parameters are given in Table~\ref{tab:device_params}.
Their maximum and minimum frequencies, at the two first-order flux-insensitive points, are measured with Ramsey experiments.
The SQUID asymmetry $d = (E_{J1}-E_{J2})/(E_{J1}+E_{J2})$, with $E_{J1}$ and $E_{J2}$ the Josephson energies of the two junctions \cite{Koch2007}, is obtained from a fit of the transmon Hamiltonian to Ramsey measurements across the tuning range.
$E_C$ and $E_{J,\mathrm{max}}$ are the values for which the transmon Hamiltonian reproduces the measured maximum frequency and anharmonicity.

The readout resonator couples to the qubit through a circular coupling pad, which lies on the carrier chip beneath the qubit island, next to the spiral inductor, see Fig.~\ref{fig:app_micrograph_with_qubit}.
The spiral inductor therefore has stray capacitances both to the qubit island and to this pad.
A finite-element simulation gives $C_\mathrm{c} = \SI{5.1}{\femto\farad}$ to the qubit island, see Fig.~\ref{fig:fig1}(d), and \SI{2.9}{\femto\farad} to the coupling pad, an upper bound since it treats the whole spiral as one conductor.
The second capacitance couples the readout resonator to the XYZ line.
The readout resonator, at \SI{6.94}{\GHz}, is detuned by \SI{1.2}{\GHz} above the maximum qubit frequency and so lies within the stop band of the filter, which transmits \SI{-29}{\dB} at the resonator frequency.
The capacitance between the spiral inductor and the coupling pad should therefore not form a significant decay channel for the readout resonator.

\section{Device Fabrication} \label{app:fabrication}

We perform the experiments on superconducting quantum devices consisting of a \SI{125}{\nano\meter} thick niobium film sputtered onto a high-resistivity silicon substrate, with $\mathrm{Al/AlO}_x\mathrm{/Al}$ Josephson junctions.
The devices are 3D-integrated with a flip-chip process, using SU-8 hard-stop spacers and indium bumps.
The device dimensions are $\SI{14.3}{mm}\times\SI{14.3}{mm}$ for the carrier chip and $\SI{12}{mm}\times\SI{12}{mm}$ for the qubit chip.
The niobium and SU-8 patterning is described in Ref.~\onlinecite{Norris2024}, and the Josephson junction fabrication and the indium deposition in Ref.~\onlinecite{Norris2026}.

\section{Experimental Setup} \label{app:setup}

For characterization, each quantum device is placed in the central opening of a double-sided gold-plated printed circuit board (PCB) installed on a copper mount. Electrical connections between the chip and the PCB across the \qty{0.1}{mm} gap are established via aluminum wire bonds with a circular cross section and a diameter of \qty{25}{\micro\meter}.

The assembled device is thermally anchored to the \qty{15}{mK} stage of a dilution refrigerator. Control and measurement signals are routed from room-temperature instruments to the quantum device through coaxial lines with the signal conditioning components shown in Fig.~\ref{fig:app_fig1}(b).
The DC bias and the flux pulses are combined at room temperature in a bias-T, whose DC arm is a low-pass filter with a \SI{1.11}{\kilo\ohm} resistor and whose RF arm is capacitively coupled with a \SI{50}{\pico\farad} capacitor.
A diplexer then combines these flux signals with the microwave drive signals; it transmits up to \SI{3}{\GHz} at its low-frequency port and from \SI{4}{\GHz} to \SI{20}{\GHz} at its high-frequency port.

Qubit operational frequencies are tuned using bias currents supplied by a DC source. Baseband control pulses are synthesized by an arbitrary waveform generator (AWG) operating at a sampling rate of \qty{2.0}{GSa/s}. These baseband waveforms are upconverted to microwave drive frequencies using an IQ mixer driven by a microwave generator acting as a local oscillator. We present the room-temperature electronics setup used for this experiment next to a standard configuration used in setups with two control lines per qubit \cite{Krinner2019} in Fig.~\ref{fig:app_fig1}.

Dispersive readout is performed by routing probe pulses from a dedicated quantum analyzer (SHFQA) to the readout feedline on the chip. The transmitted signals are subsequently passed through a low-noise amplification chain comprising a wide-bandwidth, near-quantum-limited traveling-wave parametric amplifier (TWPA)~\cite{Macklin2015} at the mixing chamber, followed by a cryogenic high-electron-mobility transistor (HEMT) amplifier, and a final amplification stage at room temperature before digitization by the SHFQA. Lastly, the captured waveforms are averaged and compared to reference traces corresponding to the qubit ground and excited states to determine the final population distribution.

\section{Attenuation Configuration} \label{app:attenuation}

\begin{figure}[t]
    \includegraphics[width=\columnwidth]{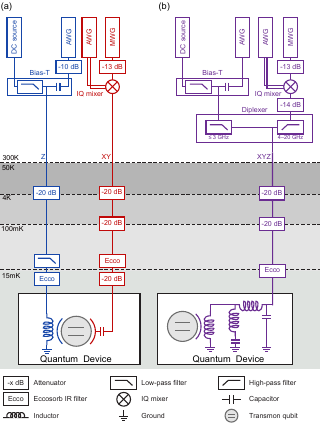}
    \caption{\label{fig:app_fig1}
    Room-temperature electronics setup and cryogenic signal-conditioning configuration (a) of a standard setup with a separate flux (Z, blue) and drive (XY, red) line per qubit \cite{Krinner2019}, and (b) of the single XYZ line (purple) per qubit used in this work. At room temperature, DC sources, arbitrary waveform generators (AWG) and microwave generators (MWG) supply the signals, which bias-Ts, IQ mixers and, in (b), a diplexer combine. The legend below the two setups explains the symbols.
    }
\end{figure}

The chosen attenuation configuration is shown alongside the standard configuration with separate drive and flux lines of Refs.~\onlinecite{Krinner2019, Norris2026} in Fig.~\ref{fig:app_fig1}.
All three lines have a \SI{20}{\dB} attenuator at the \SI{4}{K} stage.
The drive line has two further \SI{20}{\dB} attenuators, at the \SI{100}{mK} and \SI{15}{mK} stages, and an Eccosorb filter, while the flux line has no further attenuator, but a low-pass filter and a weakly attenuating Eccosorb filter.
Our XYZ line has the second \SI{20}{\dB} attenuator at the \SI{100}{mK} stage, as does the drive line, and in place of the third a strongly attenuating custom-built Eccosorb filter at the \SI{15}{mK} stage.

Cascading the attenuation and the physical temperature of each element \cite{Krinner2019}, transmission through the full \SI{66}{\dB} leaves \num{3.3e-4} photons of room-temperature radiation at \SI{5}{\GHz}.
The blackbody emission of the attenuators themselves adds at most \num{2.6e-2} if the cable loss is neglected, as in Ref.~\onlinecite{Krinner2019}.
With the cable loss assigned to the cable sections at their temperatures according to the model in Ref.~\onlinecite{Krinner2019}, we estimate between \num{9e-4} and \num{9e-3}, depending on how the temperatures are assigned. 
The lower attenuation at the lowest cryostat temperature stage, with the Eccosorb filter there rather than a \SI{20}{\dB} attenuator, explains the higher effective noise temperature at the qubit frequency compared to the drive line of Ref.~\onlinecite{Krinner2019}.
The qubit is exposed to this thermal field only through its decay into the line, at the rate $1/T_{1,\mathrm{line}}$, so the line raises its excited-state population by about $\bar{n}\,T_1/T_{1,\mathrm{line}}$ for a photon number $\bar{n}$ \cite{Jin2015b}.
With $T_1/T_{1,\mathrm{line}}$ of 0.18 and 0.23 at the lower and upper flux-insensitive points, from the simulated $T_1$ limit of the line, and the photon numbers there without cable loss, this is at most \num{8e-3} at \SI{4.30}{\GHz} and \num{3e-3} at \SI{5.76}{\GHz}, a fifth of the residual excited-state population that we measure at \SI{4.30}{\GHz}.
The neighboring XYZ lines couple to the qubit about \SI{45}{\dB} more weakly, as the drive crosstalk of App.~\ref{app:crosstalk} shows, and so contribute negligibly.
Residual excited-state populations of transmons commonly exceed what the thermal photon number of their lines would give, at the \SIrange{1}{13}{\percent} level \cite{Corcoles2011, Johnson2012, Riste2012b, Geerlings2013}, and are often attributed to hot nonequilibrium quasiparticles \cite{Wenner2012, Jin2015b, Serniak2018} or to other baths not set by the wiring \cite{Kulikov2020, Sultanov2021}.

The same cascade applied to a conventional flux line, whose only attenuation is \SI{20}{\dB} at the \SI{4}{\kelvin} stage, leaves \num{25} photons at \SI{5}{\GHz}, half of them emitted by the attenuator itself (a noise temperature of \SI{6.2}{\kelvin}), three orders of magnitude above our line.
For this reason, a conventional flux line uses a low-pass filter and a weakly attenuating Eccosorb filter at the \SI{15}{mK} stage, see Fig.~\ref{fig:app_fig1}(a).

Below \SI{1}{\GHz}, where the Eccosorb filter and the cable loss both contribute little, we measure \SIrange{41}{48}{\dB} between \SI{10}{\MHz} and \SI{1}{\GHz} for our XYZ line attenuation configuration.
Cascading the Johnson noise of the two \SI{20}{\dB} attenuators, at the measured \SI{3.2}{\kelvin} of the \SI{4}{\kelvin} stage and at \SI{100}{mK}, gives an effective noise temperature of \SI{0.16}{\kelvin} in this band, compared to \SI{6.2}{\kelvin} for the \SI{20}{\dB} at the \SI{4}{\kelvin} stage of a conventional flux line.
We consider the effect of this on flux noise through the qubit SQUID in App.~\ref{app:fluxnoise}.

\section{Flux and Drive Control} \label{app:control}

For frequency control we apply DC currents from a voltage source through the \SI{1.11}{\kilo\ohm} resistor of the bias-T at room temperature, measuring the qubit frequency at each bias current with a Ramsey sequence.
Over its entire tuning range, the frequency follows the transmon flux dispersion $\omega_{ge}\propto[\cos^2(\pi\Phi/\Phi_0)+d^2\sin^2(\pi\Phi/\Phi_0)]^{1/4}$, with a fitted SQUID asymmetry $d = 0.56$, defined in App.~\ref{app:design}, see Fig.~\ref{fig:fig3}(a).
We refer the current to the chip using the resistance of the bias-T and the attenuation of the line at low frequencies, \SI{41}{\dB}, measured from the input of the cryostat to the sample at room temperature.
Since the spiral inductor shorts the line to ground, the incident and reflected waves add in current there, so the current through the spiral is twice that of the incident wave.
The flux period then gives the mutual inductance $M$ and the current per flux quantum quoted in the main text.
This $M$ lies within \SI{4}{\percent} of its simulated value.
We do not correct the current for any offset.
The flux axis of Fig.~\ref{fig:fig3}(a) is the applied flux plus a static offset, with $\Phi = 0$ at the upper flux-insensitive point: at zero current, the flux through the SQUID lies within \SI{0.01}{\fluxquantum} of the lower flux-insensitive point, $\Phi = -\Phi_0/2$.
Such static offsets differ from qubit to qubit: at zero current, \qbthree{} lies within \SI{0.05}{\fluxquantum} of its upper flux-insensitive point.
That \qbtwo{} sits at a flux-insensitive point at zero current is therefore a coincidence of its offset, not a property of the line.

We compensate for the distortion of flux pulses on the XYZ line with predistortion filters calibrated as in Ref.~\onlinecite{Hellings2025}, applied to the waveform before it is played by the arbitrary waveform generator.
Three second-order infinite impulse response sections invert a five-exponential model of the step response of the line, with time constants of \SI{0.36}{\nano\second}, \SI{12}{\nano\second}, \SI{54}{\nano\second}, \SI{0.85}{\micro\second} and \SI{20.7}{\micro\second}, the longest of these being that of the bias-T.
A finite impulse response filter, calibrated in three successive rounds, corrects the remaining short-time response.

We verify the result with the cryoscope method of Ref.~\onlinecite{Rol2020}, which reconstructs the qubit frequency during a flux pulse from the phase the qubit accumulates in Ramsey sequences truncated at increasing times.
We apply it to a \SI{100}{\nano\second} rectangular flux pulse with \SI{1}{\nano\second} Gaussian-filtered edges, detuning the qubit by \SI{633}{\mega\hertz} below its upper flux-insensitive point.
Following Ref.~\onlinecite{Hellings2025}, we quote the deviation of the measured transition frequency from its target as a fraction of the frequency excursion.
Over the flat top of the pulse, from \SI{6}{\nano\second} after the rising edge to \SI{4}{\nano\second} before the falling edge, the root-mean-square deviation of the individual points is \SI{2.3}{\mega\hertz} (\SI{0.36}{\percent}), with a mean statistical uncertainty of a single point of \SI{1.4}{\mega\hertz}.
Averaged into \SI{10}{\nano\second} windows, the largest deviation is \SI{0.82}{\mega\hertz} (\SI{0.13}{\percent}), and eight of the nine windows lie within \SI{0.1}{\percent}.

To characterize the microwave drive, we apply pulses at the qubit transition frequency, within the stop band of the filter.
At bias points across the tuning range we calibrate the amplitude of a $\pi$ pulse with a $\sigma = \SI{16}{\nano\second}$ Gaussian envelope truncated at \SI{80}{\nano\second}.
We measure the envelope at the input of the cryostat (i.e., including cable losses and upconversion) with an oscilloscope and refer it to the chip with the measured attenuation of the line at the qubit frequency, measured as in App.~\ref{app:attenuation}, as the amplitude of the wave incident on the chip, see Fig.~\ref{fig:fig3}(b).
We quote the peak amplitude of the Gaussian envelope; for this $\pi$ pulse it corresponds to a peak Rabi frequency of \SI{13.2}{\mega\hertz}.
Referring the amplitude to the chip removes the frequency dependence of the attenuation of the line, including that of the Eccosorb filter, but not that of the stop band of the on-chip filter.
Between \SI{4.31}{\GHz} and \SI{5.71}{\GHz}, the incident amplitude falls by \SI{14}{\percent}, or \SI{1.3}{\dB}.
The circuit simulation of the qubit coupled to the filtered line, see App.~\ref{app:coherence}, predicts the same fall, see the dashed line in Fig.~\ref{fig:fig3}(b).

We characterize single-qubit gates realized with DRAG pulses \cite{Motzoi2009} of \SI{48}{\nano\second} total duration using randomized benchmarking \cite{Knill2008, Magesan2011}, with the qubit at its lower first-order flux-insensitive point. The duration of the single-qubit gates is chosen to be shorter than that of the calibration pulses above to reduce the error from decoherence.
We measure an error per Clifford of \num{6.7(4)e-4} and, with 1.125 gates per Clifford, an average error per gate of \num{6.0(4)e-4}.
With $T_1 = \SI{46.3}{\micro\second}$ and $T_{2\mathrm{e}} = \SI{60.8}{\micro\second}$ measured at the time, decoherence alone accounts for \num{4.4e-4}, or \SI{73}{\percent}, of the error per gate.
The data of Fig.~\ref{fig:fig4}(a) are corrected for state preparation and measurement errors by inverting the measured readout assignment matrix. The correction moves the intercept of the decay, but changes the fitted error per gate by only \num{4e-6}, or \SI{0.7}{\percent} of its value.

\section{Qubit Coherence} \label{app:coherence}

\begin{figure}[t]
    \includegraphics{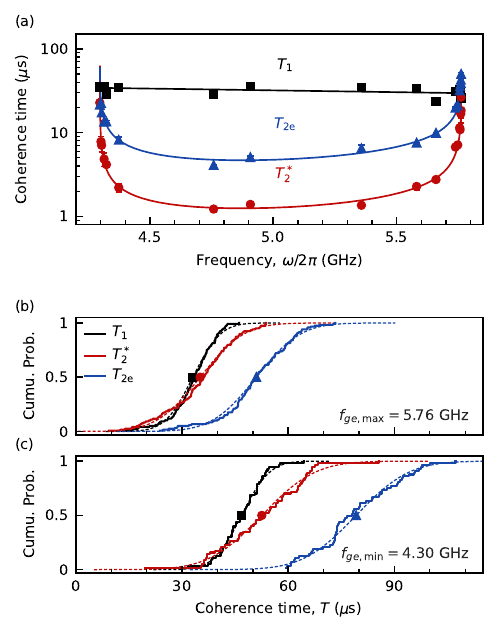}
    \caption{\label{fig:app_sweet_spot_coherence}
    (a) Coherence times $T_1$ (black squares), $T_2^*$ (red circles) and $T_{2\mathrm{e}}$ (blue triangles) of \qbtwo{} as a function of its frequency. Points are the mean of repeated measurements at each flux bias; error bars are the standard error of that mean. The $T_1$ line is a linear fit against frequency, and the $T_2^*$ and $T_{2\mathrm{e}}$ lines combine it with linear fits of the exponential dephasing rates $1/T_2-1/(2T_1)$ against the flux sensitivity.
    (b, c) Cumulative distributions of repeated measurements of $T_1$ (black), $T_2^*$ (red) and $T_{2\mathrm{e}}$ (blue) of \qbtwo{} at (b) its maximum and (c) its minimum frequency, the two first-order flux-insensitive points. Dashed lines are the cumulative distributions of Gaussians with the same mean and standard deviation, and symbols mark the means.
    }
\end{figure}

A line strongly coupled to a qubit can limit the coherence of the qubit.
Qubit coherence times fluctuate in time, mainly because two-level-system defects drift in frequency \cite{Klimov2018, Schloer2019}, as long series of repeated measurements have characterized \cite{Burnett2019, Carroll2022}, so a single measurement may not be representative of their typical values.
To characterize these fluctuations, we bias the qubit at each of its first-order flux-insensitive points and repeatedly measure $T_1$, $T_2^*$ and $T_{2\mathrm{e}}$, with \num{119} repetitions over \SI{13.2}{\hour} at the upper point and \num{57} repetitions over \SI{5.4}{\hour} at the lower one, see Figs.~\ref{fig:app_sweet_spot_coherence}(b) and \ref{fig:app_sweet_spot_coherence}(c).
We quote medians in the main text, since they are less sensitive than means to occasional drops in coherence, such as those caused by defects.
The distributions are close to Gaussian, see the dashed lines in Figs.~\ref{fig:app_sweet_spot_coherence}(b) and \ref{fig:app_sweet_spot_coherence}(c), and their means differ from the medians by at most \SI{1.1}{\micro\second}.
Their coefficients of variation, the standard deviation divided by the mean, are \numlist{0.19;0.28;0.19} for $T_1$, $T_2^*$ and $T_{2\mathrm{e}}$ at the upper point and \numlist{0.13;0.23;0.15} at the lower one.

To assess the frequency dependence of qubit coherence, we measure $T_1$, $T_2^*$ and $T_{2\mathrm{e}}$ at 18 flux bias points, see Fig.~\ref{fig:app_sweet_spot_coherence}(a).
We choose these bias points such that the flux sensitivity of the qubit, the horizontal axis of Fig.~\ref{fig:fig4}(b), is sampled evenly: most points lie close to the first-order flux-insensitive points.
Across the tuning range, $T_1$ lies between \SI{24}{\micro\second} and \SI{36}{\micro\second}, with a mean quality factor of $Q = \omega T_1 = 1.0(1)\times10^{6}$, where the parenthesized standard deviation is over the different bias points.

The $T_1$ limit of the line quoted in the main text is obtained from a circuit simulation of the qubit coupled to the filtered line, for the qubit parameters of Table~\ref{tab:device_params}; it falls monotonically from the lower to the upper flux-insensitive point. It is at least four times the $T_1$ we measure, both at these points and across the tuning range.
The test filters, whose stop-band transmission deviates from the simulated one by at most \SI{2.6}{\dB}, suggest that this limit is accurate to within a factor of two.

\section{Flux Noise} \label{app:fluxnoise}

We fit each Ramsey and echo trace of App.~\ref{app:coherence} with an oscillation decaying as $e^{-t/2T_1-(\Gamma_\phi t)^2}$, with $T_1$ fixed to the value measured at the same bias point \cite{Bylander2011}, and average $\Gamma_\phi$ over the repeated measurements at each bias point.
We obtain $\partial\omega/\partial\Phi$ from the transmon dispersion fitted in App.~\ref{app:control}, and fit $\Gamma_\phi$ against it with lines whose offset absorbs flux-independent dephasing.
The uncertainties of $\sqrt{A_\Phi}$ are the $1\sigma$ standard errors of these fits.
For $1/f$ noise with the spectral density $A_\Phi/|f|$, the slopes of these lines are $\sqrt{A_\Phi\ln 2}$ for echo and $\sqrt{A_\Phi|\ln(2\pi f_\mathrm{low}t)|}$ for Ramsey sequences \cite{Ithier2005}, where $f_\mathrm{low}$ is the low-frequency cutoff of the noise and $t$ the free-evolution time.
The echo refocuses slow noise, so that its slope does not depend on $f_\mathrm{low}$; it is most sensitive to noise at frequencies of about half the inverse decay time \cite{Bylander2011}, between about \SI{5}{\kilo\hertz} and \SI{100}{\kilo\hertz} for the echo decay times of \SIrange{6}{90}{\micro\second} we measure.
For the Ramsey slope we use the conventional $f_\mathrm{low} = \SI{1}{\hertz}$ and $t = \SI{10}{\micro\second}$ \cite{Hutchings2017}, so that our values compare directly with those reported elsewhere.
We obtain \qty{6.9(2)}{\microfluxPerRtHz} from Ramsey and \qty{6.4(2)}{\microfluxPerRtHz} from Hahn echo measurements.
Fitting the decays with exponentials instead, and $\Gamma_\phi = 1/T_2-1/(2T_1)$ against $\partial\omega/\partial\Phi$ as in Ref.~\onlinecite{Hutchings2017}, gives \qty{8.5(3)}{\microfluxPerRtHz} from the Ramsey and \qty{8.0(4)}{\microfluxPerRtHz} from the echo measurements, about \SI{20}{\percent} more.
We take the Gaussian fits as our result, since $1/f$ noise produces Gaussian decays, and give the exponential ones for comparison with Ref.~\onlinecite{Hutchings2017}.

We analyze the device of Ref.~\onlinecite{Norris2026} in the same way, giving \qty{9.2(5)}{\microfluxPerRtHz} from Ramsey measurements and \qty{7.5(3)}{\microfluxPerRtHz} from Hahn echo measurements.
The SQUID loops of both devices have the same layout, a slot of about \SI{9}{\micro\meter} by \SI{26}{\micro\meter} between the two junctions, with an area of \SI{210}{\micro\meter\squared}, cut into the niobium film between the qubit island and the ground plane, see Figs.~\ref{fig:fig1}(c) and \ref{fig:fig1}(f).
We therefore measure no additional flux noise through the XYZ line.

We consider two mechanisms through which the larger mutual inductance of the XYZ line may add flux noise.
The first is white flux noise, such as the Johnson noise of the attenuators of the line.
In App.~\ref{app:attenuation}, we estimate a noise temperature $T$ of \SI{0.16}{\kelvin} below \SI{1}{\GHz}.
This drives a current noise $S_I = 4k_\mathrm{B}T/Z_0$, with $Z_0 = \SI{50}{\ohm}$, through the shorted end of the line, which through $M$ is a white flux noise $\sqrt{S_\Phi} = M\sqrt{S_I} = \qty{0.013}{\microfluxPerRtHz}$ at the SQUID.
White flux noise makes the coherence decay as $e^{-\Gamma_\phi^\mathrm{w}t}$, with $\Gamma_\phi^\mathrm{w} = \tfrac{1}{4}(\partial\omega/\partial\Phi)^2 S_\Phi$ \cite{Krinner2019} growing quadratically with the flux sensitivity rather than linearly as for $1/f$ noise.
At our largest measured flux sensitivity, $\partial\omega/\partial\Phi = 2\pi\times\SI{4.69}{\GHz}/\Phi_0$, this Johnson noise limits the dephasing time to $1/\Gamma_\phi^\mathrm{w} = \SI{28}{\micro\second}$, compared to the echo dephasing time $1/\Gamma_\phi = \SI{6.2}{\micro\second}$ we observe there.
Thus, this noise contributes about a fifth of the exponent of the echo decay at our largest flux sensitivity, and less at all other bias points, since its dephasing rate grows quadratically with the flux sensitivity.
For the lower-attenuation configuration (\SI{20}{\dB}) of a conventional flux line, the same $M$ would bound the dephasing time to \SI{0.7}{\micro\second}, shorter than what we measure.
A conventional line tolerates that configuration only because of its smaller mutual inductance of \SI{2.4}{\pico\henry}, giving a dephasing time bound of \SI{500}{\micro\second}.
The additional \SI{20}{\dB} of attenuation also suppresses other current noise originating at room temperature, such as that of the room-temperature electronics, by the same factor.

The second is triboelectric noise.
The vibrations of the pulse-tube cooler of the dilution refrigerator extend to the cables, in particular to those between the \SI{20}{\dB} attenuator at the \SI{100}{mK} stage and the sample mount.
In the gate voltages of spin qubits, the resulting triboelectric noise has been shown to be a relevant dephasing mechanism that needs to be suppressed with appropriate cable engineering~\cite{Kalra2016a}.
Its spectrum is expected to peak around \SI{10}{\kilo\hertz}, so that it would dephase the qubit in a Ramsey measurement, with a Gaussian-like decay, but be refocused in a Hahn echo measurement.
In our experiment, we use unjacketed semi-rigid copper cables for this part of the setup.
Such noise would raise the Ramsey value of $\sqrt{A_\Phi}$ relative to the echo value; their ratio, 1.08(5), does not exceed the 1.23(8) of the device of Ref.~\onlinecite{Norris2026}, so we find no evidence of this.

\section{Crosstalk} \label{app:crosstalk}

We characterize three crosstalk channels on the same pair of neighboring qubits, \qbtwo{} and \qbthree{}, separated by \SI{2.3}{\milli\meter}: static (DC) and pulsed flux crosstalk, and microwave drive crosstalk.
We refer to the XYZ lines of \qbone{}, \qbtwo{} and \qbthree{} as lines 1, 2 and 3.

\begin{figure*}[t]
    \includegraphics[width=\textwidth]{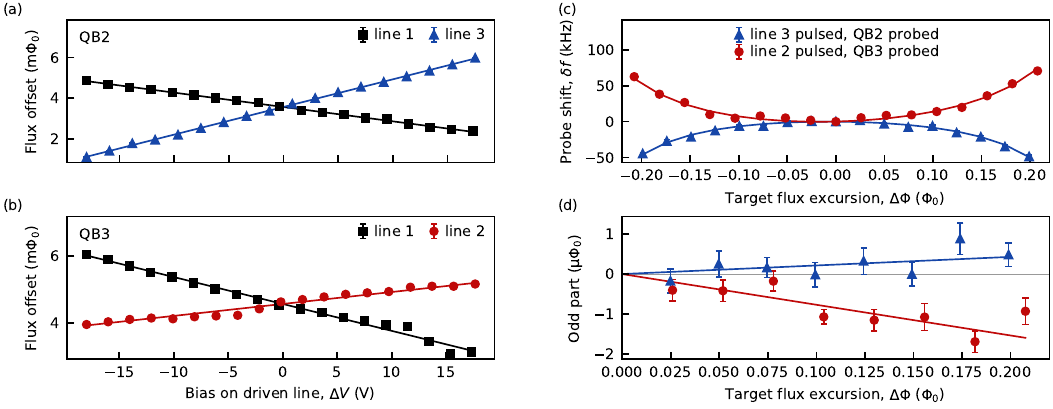}
    \caption{\label{fig:app_crosstalk}
    (a, b) Flux offset of (a) \qbtwo{} and (b) \qbthree{} from a first-order flux-insensitive point as a function of the DC bias voltage applied at room temperature to line 1 (black squares), line 2 (red circles) or line 3 (blue triangles), with linear fits (lines). On the qubit that owns the line, \SI{1}{V} corresponds to about \SI{0.5}{\fluxquantum} (\SI{1.98}{V} and \SI{2.09}{V} per flux quantum for lines 2 and 3), so that the sweeps span about $\pm7.5\,\Phi_0$ there.
    (c) Frequency shift of the probe qubit as a function of the flux excursion of the pulsed target qubit, for line 3 pulsed and \qbtwo{} probed (blue triangles) and for line 2 pulsed and \qbthree{} probed (red circles), with fits of the dispersive shift, which dominates, and of a term linear in the pulse amplitude (lines).
    (d) The part of the frequency shift in (c) that is odd in the pulse amplitude, expressed as flux at the SQUID of the probe qubit, with linear fits through the origin (lines).
    Error bars are the standard errors of the Ramsey fits.
    }
\end{figure*}

\subsection{DC flux crosstalk}

DC flux crosstalk is the frequency change of a flux-tunable qubit in response to a DC current on the flux line of another qubit, relative to the change the same current produces on its own line.
We vary the DC bias on one line, measure the frequencies of \qbtwo{} and \qbthree{} at every step with Ramsey sequences, and fit each sweep with the calibrated flux-frequency model of the respective qubit, see Figs.~\ref{fig:app_crosstalk}(a) and \ref{fig:app_crosstalk}(b).
We obtain \num{2.69(26)e-4} for \qbtwo{} responding to a current on line 3 and \num{7.5(7)e-5} for \qbthree{} responding to line 2, each normalized to the response of the same qubit to its own line.
Other works, such as Refs.~\onlinecite{Abrams2019, Kosen2024}, normalize instead to the response of the qubit that owns the driven line, which gives \num{2.86(27)e-4} and \num{7.1(7)e-5} for our device.
The two normalizations differ only by the ratio of the couplings of lines 2 and 3 to their own qubits, about \SI{6}{\percent} for our device.
The line of \qbone{} gives \num{1.40(3)e-4} on \qbtwo{} and \num{1.70(8)e-4} on \qbthree{} in the first normalization.
The uncertainty, \SIrange{2}{10}{\percent} per element, is set by slow drifts in the frequency of the probed qubit, for example from low-frequency flux noise, between and during the sweeps, rather than by the Ramsey measurements.

Our largest value, \num{2.86e-4} in the normalization of Ref.~\onlinecite{Kosen2024}, lies a factor of 4.5 below the maximum of \num{1.3e-3} and below the average of \num{5e-4} over 240 pairs of flux lines and coupler SQUIDs of the flip-chip processor of that work, although ours come from one pair of qubits rather than from a systematic analysis of a processor with many qubits.
There, the flux lines are covered by aluminum ``tunnel'' structures that connect the ground planes on either side of the line, shielding the field of the return current. The XYZ line could be combined with such shielding to reduce the crosstalk further.

\subsection{Pulsed flux crosstalk}

To bound the pulsed flux crosstalk, we apply net-zero flux pulses \cite{Rol2019} over a range of amplitudes to the line of one qubit of the pair, the target qubit, biased at a first-order flux-insensitive point.
These are two rectangular pulses of \SI{250}{\nano\second} and opposite sign, separated by \SI{250}{\nano\second}.
With a Ramsey sequence we measure the frequency of the other qubit, the probe qubit, biased close to its point of maximum flux sensitivity \cite{Abrams2019, Krinner2022}, and then exchange the roles of the two qubits.
At the largest pulse amplitude, the target qubit remains detuned by more than \SI{0.5}{\giga\hertz} from the probe qubit.
Nonetheless, the frequency shift of the probe qubit is dominated by the dispersive shift $J^2/\Delta$ from its coupling to the target qubit, \mbox{$2J = \SI{13.8(2)}{\mega\hertz}$} measured independently, as the pulse reduces their detuning $\Delta$, see Fig.~\ref{fig:app_crosstalk}(c).
We separate the two contributions by the sign of the pulse: the dispersive shift is sign-independent, since the target qubit, biased at a flux-insensitive point, responds in frequency only to the magnitude of the pulse, whereas the frequency shift from flux crosstalk is sign-dependent, since the probe qubit is biased at a point of maximum flux sensitivity.
From the part of the shift odd in the pulse amplitude, see Fig.~\ref{fig:app_crosstalk}(d), we bound the pulsed flux crosstalk at $9.6\times10^{-6}$ (\SI{-100}{\decibel}) with \SI{95}{\percent} confidence, normalized, like the DC values of the main text, to the response of the probe qubit to its own line.
It is a bound rather than a measurement, because a small error in the bias of the target qubit would also make the dispersive shift depend on the sign of the pulse.
For a flux pulse of \SI{0.2}{\fluxquantum} on the target qubit, the bound corresponds to at most about \SI{2}{\micro\fluxquantum} at the SQUID of the probe qubit, which shifts its frequency by less than \SI{10}{\kilo\hertz} even at our largest flux sensitivity.

The bound lies more than an order of magnitude below the medians, \num{3.2e-4} and \num{4.6e-4}, of the crosstalk matrices reported for \SI{60}{\nano\second} net-zero flux pulses on a planar 17-qubit device \cite{Krinner2022} and for \SI{100}{\nano\second} flux pulses on a 16-qubit flip-chip device \cite{Barrett2023}.
We used longer flux pulses to increase the measured phase shift and accurately measure the crosstalk.
Longer pulses have greater spectral weight at lower frequencies, near \SI{1}{\mega\hertz} in our case, closer to DC, where the crosstalk is larger \cite{Abrams2019, Barrett2023}.
A reduction in flux crosstalk is expected from the mutual inductance of the XYZ line: for the same stray flux per unit current, the 26 times stronger coupling of each qubit to its own line lowers the crosstalk by the same factor.
As also found in Refs.~\onlinecite{Abrams2019, Barrett2023}, our pulsed flux crosstalk is substantially lower than the DC value. 

\subsection{Microwave drive crosstalk}

We measure microwave drive crosstalk by driving each qubit through the line of its neighbor and normalize its Rabi rate to that of the neighbor driven through the same line \cite{Kosen2024, Song2026e}.
We refer each Rabi rate to the amplitude of the wave incident on the chip, as in App.~\ref{app:control}, to remove the frequency-dependent attenuation of the line.
This gives the values quoted in the main text.
Normalized instead to the Rabi rate of each qubit driven through its own line, so that both rates are measured at the same frequency, \qbtwo{} driven through line 3 and \qbthree{} driven through line 2 give \SI{0.51(5)}{\percent} and \SI{0.54(5)}{\percent} in amplitude, \SI{-45.9}{\decibel} and \SI{-45.4}{\decibel} in power, consistent with these values.

\bibliography{QudevRefDB}

@Article{Abrams2019,
  author       = {Abrams, D. M. and Didier, N. and Caldwell, S. A. and Johnson, B. R. and Ryan, C. A.},
  creationdate = {2019-09-05},
  journal      = {Phys. Rev. Applied},
  title        = {Methods for Measuring Magnetic Flux Crosstalk Between Tunable Transmons},
  year         = {2019},
  arxiv        = {https://arxiv.org/abs/1908.11856},
  pages        = {064022},
  volume       = {12},
  doi          = {10.1103/PhysRevApplied.12.064022},
  issue        = {6},
  month        = {Dec},
  publisher    = {American Physical Society},
  url          = {https://doi.org/10.1103/PhysRevApplied.12.064022},
}

@Article{Acharya2023,
  author       = {Rajeev Acharya and Igor Aleiner and Richard Allen and Trond I. Andersen and Markus Ansmann and Frank Arute and Kunal Arya and Abraham Asfaw and Juan Atalaya and Ryan Babbush and Dave Bacon and Joseph C. Bardin and Joao Basso and Andreas Bengtsson and Sergio Boixo and Gina Bortoli and Alexandre Bourassa and Jenna Bovaird and Leon Brill and Michael Broughton and Bob B. Buckley and David A. Buell and Tim Burger and Brian Burkett and Nicholas Bushnell and Yu Chen and Zijun Chen and Ben Chiaro and Josh Cogan and Roberto Collins and Paul Conner and William Courtney and Alexander L. Crook and Ben Curtin and Dripto M. Debroy and Alexander Del Toro Barba and Sean Demura and Andrew Dunsworth and Daniel Eppens and Catherine Erickson and Lara Faoro and Edward Farhi and Reza Fatemi and Leslie Flores Burgos and Ebrahim Forati and Austin G. Fowler and Brooks Foxen and William Giang and Craig Gidney and Dar Gilboa and Marissa Giustina and Alejandro Grajales Dau and Jonathan A. Gross and Steve Habegger and Michael C. Hamilton and Matthew P. Harrigan and Sean D. Harrington and Oscar Higgott and Jeremy Hilton and Markus Hoffmann and Sabrina Hong and Trent Huang and Ashley Huff and William J. Huggins and Lev B. Ioffe and Sergei V. Isakov and Justin Iveland and Evan Jeffrey and Zhang Jiang and Cody Jones and Pavol Juhas and Dvir Kafri and Kostyantyn Kechedzhi and Julian Kelly and Tanuj Khattar and Mostafa Khezri and Mária Kieferová and Seon Kim and Alexei Kitaev and Paul V. Klimov and Andrey R. Klots and Alexander N. Korotkov and Fedor Kostritsa and John Mark Kreikebaum and David Landhuis and Pavel Laptev and Kim-Ming Lau and Lily Laws and Joonho Lee and Kenny Lee and Brian J. Lester and Alexander Lill and Wayne Liu and Aditya Locharla and Erik Lucero and Fionn D. Malone and Orion Martin and Jarrod R. McClean and Trevor McCourt and Matt McEwen and Anthony Megrant and Bernardo Meurer Costa and Xiao Mi and Kevin C. Miao and Masoud Mohseni and Shirin Montazeri and Alexis Morvan and Emily Mount and Wojciech Mruczkiewicz and Ofer Naaman and Matthew Neeley and Charles Neill and Ani Nersisyan and Hartmut Neven and Michael Newman and Jiun How Ng and Anthony Nguyen and Murray Nguyen and Murphy Yuezhen Niu and Thomas E. O’Brien and Alex Opremcak and John Platt and Andre Petukhov and Rebecca Potter and Leonid P. Pryadko and Chris Quintana and Pedram Roushan and Nicholas C. Rubin and Negar Saei and Daniel Sank and Kannan Sankaragomathi and Kevin J. Satzinger and Henry F. Schurkus and Christopher Schuster and Michael J. Shearn and Aaron Shorter and Vladimir Shvarts and Jindra Skruzny and Vadim Smelyanskiy and W. Clarke Smith and George Sterling and Doug Strain and Marco Szalay and Alfredo Torres and Guifre Vidal and Benjamin Villalonga and Catherine Vollgraff Heidweiller and Theodore White and Cheng Xing and Z. Jamie Yao and Ping Yeh and Juhwan Yoo and Grayson Young and Adam Zalcman and Yaxing Zhang and Ningfeng Zhu},
  creationdate = {2023-03-02},
  journal      = {Nature},
  title        = {Suppressing quantum errors by scaling a surface code logical qubit},
  year         = {2023},
  issn         = {1476-4687},
  number       = {7949},
  pages        = {676--681},
  volume       = {614},
  doi          = {10.1038/s41586-022-05434-1},
  month        = feb,
  publisher    = {Nature Publishing Group},
  url          = {https://doi.org/10.1038/s41586-022-05434-1},
}

@Article{Acharya2025,
  author       = {Acharya, Rajeev and Abanin, Dmitry A. and Aghababaie-Beni, Laleh and Aleiner, Igor and Andersen, Trond I. and Ansmann, Markus and Arute, Frank and Arya, Kunal and Asfaw, Abraham and Astrakhantsev, Nikita and Atalaya, Juan and Babbush, Ryan and Bacon, Dave and Ballard, Brian and Bardin, Joseph C. and Bausch, Johannes and Bengtsson, Andreas and Bilmes, Alexander and Blackwell, Sam and Boixo, Sergio and Bortoli, Gina and Bourassa, Alexandre and Bovaird, Jenna and Brill, Leon and Broughton, Michael and Browne, David A. and Buchea, Brett and Buckley, Bob B. and Buell, David A. and Burger, Tim and Burkett, Brian and Bushnell, Nicholas and Cabrera, Anthony and Campero, Juan and Chang, Hung-Shen and Chen, Yu and Chen, Zijun and Chiaro, Ben and Chik, Desmond and Chou, Charina and Claes, Jahan and Cleland, Agnetta Y. and Cogan, Josh and Collins, Roberto and Conner, Paul and Courtney, William and Crook, Alexander L. and Curtin, Ben and Das, Sayan and Davies, Alex and De Lorenzo, Laura and Debroy, Dripto M. and Demura, Sean and Devoret, Michel and Di Paolo, Agustin and Donohoe, Paul and Drozdov, Ilya and Dunsworth, Andrew and Earle, Clint and Edlich, Thomas and Eickbusch, Alec and Elbag, Aviv Moshe and Elzouka, Mahmoud and Erickson, Catherine and Faoro, Lara and Farhi, Edward and Ferreira, Vinicius S. and Burgos, Leslie Flores and Forati, Ebrahim and Fowler, Austin G. and Foxen, Brooks and Ganjam, Suhas and Garcia, Gonzalo and Gasca, Robert and Genois, {\'E}lie and Giang, William and Gidney, Craig and Gilboa, Dar and Gosula, Raja and Dau, Alejandro Grajales and Graumann, Dietrich and Greene, Alex and Gross, Jonathan A. and Habegger, Steve and Hall, John and Hamilton, Michael C. and Hansen, Monica and Harrigan, Matthew P. and Harrington, Sean D. and Heras, Francisco J. H. and Heslin, Stephen and Heu, Paula and Higgott, Oscar and Hill, Gordon and Hilton, Jeremy and Holland, George and Hong, Sabrina and Huang, Hsin-Yuan and Huff, Ashley and Huggins, William J. and Ioffe, Lev B. and Isakov, Sergei V. and Iveland, Justin and Jeffrey, Evan and Jiang, Zhang and Jones, Cody and Jordan, Stephen and Joshi, Chaitali and Juhas, Pavol and Kafri, Dvir and Kang, Hui and Karamlou, Amir H. and Kechedzhi, Kostyantyn and Kelly, Julian and Khaire, Trupti and Khattar, Tanuj and Khezri, Mostafa and Kim, Seon and Klimov, Paul V. and Klots, Andrey R. and Kobrin, Bryce and Kohli, Pushmeet and Korotkov, Alexander N. and Kostritsa, Fedor and Kothari, Robin and Kozlovskii, Borislav and Kreikebaum, John Mark and Kurilovich, Vladislav D. and Lacroix, Nathan and Landhuis, David and Lange-Dei, Tiano and Langley, Brandon W. and Laptev, Pavel and Lau, Kim-Ming and Le Guevel, Lo{\"i}ck and Ledford, Justin and Lee, Joonho and Lee, Kenny and Lensky, Yuri D. and Leon, Shannon and Lester, Brian J. and Li, Wing Yan and Li, Yin and Lill, Alexander T. and Liu, Wayne and Livingston, William P. and Locharla, Aditya and Lucero, Erik and Lundahl, Daniel and Lunt, Aaron and Madhuk, Sid and Malone, Fionn D. and Maloney, Ashley and Mandr{\`a}, Salvatore and Manyika, James and Martin, Leigh S. and Martin, Orion and Martin, Steven and Maxfield, Cameron and McClean, Jarrod R. and McEwen, Matt and Meeks, Seneca and Megrant, Anthony and Mi, Xiao and Miao, Kevin C. and Mieszala, Amanda and Molavi, Reza and Molina, Sebastian and Montazeri, Shirin and Morvan, Alexis and Movassagh, Ramis and Mruczkiewicz, Wojciech and Naaman, Ofer and Neeley, Matthew and Neill, Charles and Nersisyan, Ani and Neven, Hartmut and Newman, Michael and Ng, Jiun How and Nguyen, Anthony and Nguyen, Murray and Ni, Chia-Hung and Niu, Murphy Yuezhen and O'Brien, Thomas E. and Oliver, William D. and Opremcak, Alex and Ottosson, Kristoffer and Petukhov, Andre and Pizzuto, Alex and Platt, John and Potter, Rebecca and Pritchard, Orion and Pryadko, Leonid P. and Quintana, Chris and Ramachandran, Ganesh and Reagor, Matthew J. and Redding, John and Rhodes, David M. and Roberts, Gabrielle and Rosenberg, Eliott and Rosenfeld, Emma and Roushan, Pedram and Rubin, Nicholas C. and Saei, Negar and Sank, Daniel and Sankaragomathi, Kannan and Satzinger, Kevin J. and Schurkus, Henry F. and Schuster, Christopher and Senior, Andrew W. and Shearn, Michael J. and Shorter, Aaron and Shutty, Noah and Shvarts, Vladimir and Singh, Shraddha and Sivak, Volodymyr and Skruzny, Jindra and Small, Spencer and Smelyanskiy, Vadim and Smith, W. Clarke and Somma, Rolando D. and Springer, Sofia and Sterling, George and Strain, Doug and Suchard, Jordan and Szasz, Aaron and Sztein, Alex and Thor, Douglas and Torres, Alfredo and Torunbalci, M. Mert and Vaishnav, Abeer and Vargas, Justin and Vdovichev, Sergey and Vidal, Guifre and Villalonga, Benjamin and Heidweiller, Catherine Vollgraff and Waltman, Steven and Wang, Shannon X. and Ware, Brayden and Weber, Kate and Weidel, Travis and White, Theodore and Wong, Kristi and Woo, Bryan W. K. and Xing, Cheng and Yao, Z. Jamie and Yeh, Ping and Ying, Bicheng and Yoo, Juhwan and Yosri, Noureldin and Young, Grayson and Zalcman, Adam and Zhang, Yaxing and Zhu, Ningfeng and Zobrist, Nicholas},
  creationdate = {2025-01-09T10:54:28},
  journal      = {Nature},
  title        = {Quantum error correction below the surface code threshold},
  year         = {2025},
  issn         = {1476-4687},
  number       = {8052},
  pages        = {920-926},
  volume       = {638},
  day          = {01},
  doi          = {10.1038/s41586-024-08449-y},
  url          = {https://doi.org/10.1038/s41586-024-08449-y},
}

@Article{An2025a,
  author       = {An, J. and Zhang, H. and Ding, Q. and Ding, L. and Sung, Y. and Winik, R. and Kim, J. and Rosen, I. T. and Azar, K. and Pi\~nero, R. D. and Gertler, J. M. and Gingras, M. and Niedzielski, B. M. and Stickler, H. and Schwartz, M. E. and Wang, J. \^I. and Orlando, T. P. and Gustavsson, S. and Hays, M. and Grover, J. A. and Serniak, K. and Oliver, W. D.},
  journal      = {Phys. Rev. Applied},
  title        = {{$ZZ$}-free two-transmon {$CZ$} gate mediated by a fluxonium coupler},
  year         = {2026},
  pages        = {014076},
  volume       = {26},
  doi          = {10.1103/9k19-c99g},
  arxiv        = {https://arxiv.org/abs/2511.02115},
  url          = {https://doi.org/10.1103/9k19-c99g},
}

@Article{Arute2019,
  author       = {Frank Arute and Kunal Arya and Ryan Babbush and Dave Bacon and Joseph C. Bardin and Rami Barends and Rupak Biswas and Sergio Boixo and Fernando G. S. L. Brandao and David A. Buell and Brian Burkett and Yu Chen and Zijun Chen and Ben Chiaro and Roberto Collins and William Courtney and Andrew Dunsworth and Edward Farhi and Brooks Foxen and Austin Fowler and Craig Gidney and Marissa Giustina and Rob Graff and Keith Guerin and Steve Habegger and Matthew P. Harrigan and Michael J. Hartmann and Alan Ho and Markus Hoffmann and Trent Huang and Travis S. Humble and Sergei V. Isakov and Evan Jeffrey and Zhang Jiang and Dvir Kafri and Kostyantyn Kechedzhi and Julian Kelly and Paul V. Klimov and Sergey Knysh and Alexander Korotkov and Fedor Kostritsa and David Landhuis and Mike Lindmark and Erik Lucero and Dmitry Lyakh and Salvatore Mandr{\`{a}} and Jarrod R. McClean and Matthew McEwen and Anthony Megrant and Xiao Mi and Kristel Michielsen and Masoud Mohseni and Josh Mutus and Ofer Naaman and Matthew Neeley and Charles Neill and Murphy Yuezhen Niu and Eric Ostby and Andre Petukhov and John C. Platt and Chris Quintana and Eleanor G. Rieffel and Pedram Roushan and Nicholas C. Rubin and Daniel Sank and Kevin J. Satzinger and Vadim Smelyanskiy and Kevin J. Sung and Matthew D. Trevithick and Amit Vainsencher and Benjamin Villalonga and Theodore White and Z. Jamie Yao and Ping Yeh and Adam Zalcman and Hartmut Neven and John M. Martinis},
  creationdate = {2019-10-31},
  journal      = {Nature},
  title        = {Quantum supremacy using a programmable superconducting processor},
  year         = {2019},
  number       = {7779},
  pages        = {505--510},
  volume       = {574},
  doi          = {10.1038/s41586-019-1666-5},
  month        = oct,
  publisher    = {Springer Science and Business Media {LLC}},
  url          = {https://doi.org/10.1038/s41586-019-1666-5},
}

@Article{Barends2013,
  author       = {Barends, R. and Kelly, J. and Megrant, A. and Sank, D. and Jeffrey, E. and Chen, Y. and Yin, Y. and Chiaro, B. and Mutus, J. and Neill, C. and O'Malley, P. and Roushan, P. and Wenner, J. and White, T. C. and Cleland, A. N. and Martinis, John M.},
  creationdate = {2013-08-28},
  journal      = {Phys. Rev. Lett.},
  title        = {Coherent {Josephson} Qubit Suitable for Scalable Quantum Integrated Circuits},
  year         = {2013},
  arxiv        = {arXiv:1304.2322},
  number       = {8},
  pages        = {080502},
  volume       = {111},
  doi          = {10.1103/PhysRevLett.111.080502},
  month        = {Aug},
  publisher    = {American Physical Society},
  refid        = {10.1103/PhysRevLett.111.080502},
  url          = {https://doi.org/10.1103/PhysRevLett.111.080502},
}

@Article{Barends2014,
  author       = {Barends, R. and Kelly, J. and Megrant, A. and Veitia, A. and Sank, D. and Jeffrey, E. and White, T. C. and Mutus, J. and Fowler, A. G. and Campbell, B. and Chen, Y. and Chen, Z. and Chiaro, B. and Dunsworth, A. and Neill, C. and {O'Malley}, P. and Roushan, P. and Vainsencher, A. and Wenner, J. and Korotkov, A. N. and Cleland, A. N. and Martinis, John M.},
  creationdate = {2014-01-01},
  journal      = {Nature},
  title        = {Superconducting quantum circuits at the surface code threshold for fault tolerance},
  year         = {2014},
  arxiv        = {1402.4848},
  issn         = {0028-0836},
  number       = {7497},
  pages        = {500--503},
  volume       = {508},
  doi          = {10.1038/nature13171},
  month        = {Apr},
  url          = {https://doi.org/10.1038/nature13171},
  urldate      = {2014-04-30},
}

@Article{Barrett2023,
  author       = {Barrett, Cora N. and Karamlou, Amir H. and Muschinske, Sarah E. and Rosen, Ilan T. and Braum\"uller, Jochen and Das, Rabindra and Kim, David K. and Niedzielski, Bethany M. and Schuldt, Meghan and Serniak, Kyle and Schwartz, Mollie E. and Yoder, Jonilyn L. and Orlando, Terry P. and Gustavsson, Simon and Grover, Jeffrey A. and Oliver, William D.},
  creationdate = {2023-09-14},
  journal      = {Phys. Rev. Applied},
  title        = {Learning-Based Calibration of Flux Crosstalk in Transmon Qubit Arrays},
  year         = {2023},
  arxiv        = {arXiv:2303.03347},
  pages        = {024070},
  volume       = {20},
  doi          = {10.1103/PhysRevApplied.20.024070},
  issue        = {2},
  month        = {Aug},
  numpages     = {18},
  publisher    = {American Physical Society},
  url          = {https://link.aps.org/doi/10.1103/PhysRevApplied.20.024070},
}

@Article{Besedin2026,
  author       = {Besedin, Ilya and Kerschbaum, Michael and Knoll, Jonathan and Hesner, Ian and B\"{o}deker, Lukas and Colmenarez, Luis and Hofele, Luca and Lacroix, Nathan and Hellings, Christoph and Swiadek, Fran\c{c}ois and Flasby, Alexander and Bahrami Panah, Mohsen and Colao Zanuz, Dante and M\"{u}ller, Markus and Wallraff, Andreas},
  creationdate = {2026-02-03},
  date         = {2026-01-30},
  journal      = {Nat. Phys.},
  title        = {Lattice surgery realized on two distance-three repetition codes with superconducting qubits},
  year         = {2026},
  arxiv        = {https://arxiv.org/abs/2501.04612},
  issn         = {1745-2481},
  number       = {2},
  pages        = {189},
  volume       = {22},
  doi          = {10.1038/s41567-025-03090-6},
  month        = jan,
  publisher    = {Springer Science and Business Media LLC},
  url          = {http://dx.doi.org/10.1038/s41567-025-03090-6},
}

@Article{Braumueller2020,
  author       = {Braum\"uller, Jochen and Ding, Leon and Veps\"al\"ainen, Antti P. and Sung, Youngkyu and Kjaergaard, Morten and Menke, Tim and Winik, Roni and Kim, David and Niedzielski, Bethany M. and Melville, Alexander and Yoder, Jonilyn L. and Hirjibehedin, Cyrus F. and Orlando, Terry P. and Gustavsson, Simon and Oliver, William D.},
  creationdate = {2020-06-04},
  journal      = {Phys. Rev. Applied},
  title        = {Characterizing and Optimizing Qubit Coherence Based on {SQUID} Geometry},
  year         = {2020},
  arxiv        = {https://arxiv.org/abs/2002.09372},
  pages        = {054079},
  volume       = {13},
  doi          = {10.1103/PhysRevApplied.13.054079},
  issue        = {5},
  month        = may,
  numpages     = {11},
  publisher    = {American Physical Society},
  url          = {https://link.aps.org/doi/10.1103/PhysRevApplied.13.054079},
}

@Article{Bravyi2022a,
  author       = {Bravyi, Sergey and Dial, Oliver and Gambetta, Jay M. and Gil, Darío and Nazario, Zaira},
  creationdate = {2023-09-25T16:04:43},
  journal      = {J. Appl. Phys.},
  title        = {{The future of quantum computing with superconducting qubits}},
  year         = {2022},
  issn         = {0021-8979},
  number       = {16},
  pages        = {160902},
  volume       = {132},
  doi          = {10.1063/5.0082975},
  month        = {10},
  url          = {https://doi.org/10.1063/5.0082975},
}

@Article{Burnett2019,
  author       = {Burnett, J. and Bengtsson, A. and Scigliuzzo, M. and Niepce, D. and Kudra, M. and Delsing, P. and Bylander, J.},
  creationdate = {2019-07-11},
  journal      = {npj Quantum Inf.},
  title        = {Decoherence benchmarking of superconducting qubits},
  year         = {2019},
  arxiv        = {arXiv:1901.04417},
  pages        = {54},
  volume       = {5},
  url          = {https://arxiv.org/abs/1901.04417},
}

@Article{Bylander2011,
  author       = {Bylander, J. and Gustavsson, S. and Yan, F. and Yoshihara, F. and Harrabi, K. and Fitch, G. and Cory, D. G. and Nakamura, Y. and Tsai, J.-S. and Oliver, W. D.},
  creationdate = {2011-08-04},
  journal      = {Nat. Phys.},
  title        = {Noise spectroscopy through dynamical decoupling with a superconducting flux qubit},
  year         = {2011},
  pages        = {565--570},
  volume       = {7},
  doi          = {10.1038/nphys1994},
  url          = {https://doi.org/10.1038/nphys1994},
}

@Article{Carroll2022,
  author       = {Carroll, M. and Rosenblatt, S. and Jurcevic, P. and Lauer, I. and Kandala, A.},
  creationdate = {2022-11-22},
  journal      = {npj Quantum Inf.},
  title        = {Dynamics of superconducting qubit relaxation times},
  year         = {2022},
  arxiv        = {https://arxiv.org/abs/2105.15201},
  doi          = {10.1038/s41534-022-00643-y},
  url          = {https://www.nature.com/articles/s41534-022-00643-y},
  volume       = {8},
  pages        = {132},
}

@Article{Chen2019k,
  author       = {Chen, Olivia and Cai, Ruizhe and Wang, Yanzhi and Ke, Fei and Yamae, Taiki and Saito, Ro and Takeuchi, Naoki and Yoshikawa, Nobuyuki},
  creationdate = {2019-12-23},
  journal      = {Sci. Rep.},
  title        = {Adiabatic Quantum-Flux-Parametron: Towards Building Extremely Energy-Efficient Circuits and Systems},
  year         = {2019},
  issn         = {2045-2322},
  number       = {1},
  pages        = {10514},
  volume       = {9},
  day          = {19},
  doi          = {10.1038/s41598-019-46595-w},
  month        = {Jul},
  url          = {https://doi.org/10.1038/s41598-019-46595-w},
}

@Article{Chu2022a,
  author       = {Chu, J. and He, X. and Zhou, Y. and Yuan, J. and Zhang, L. and Guo, Q. and Hai, Y. and Han, Z. and Hu, C. and Huang, W. and Jia, H. and Jiao, D. and Liu, Y. and Ni, Z. and Pan, X. and Qiu, J. and Wei, W. and Yang, Z. and Zhang, J. and Zhang, Z. and Zou, W. and Chen, Y. and Deng, X. and Deng, X. and Hu, L. and Li, J. and Tan, D. and Xu, Y. and Yan, T. and Sun, X. and Yan, F. and Yu, D.},
  creationdate = {2022-11-23},
  journal      = {Nat. Phys.},
  title        = {Scalable algorithm simplification using quantum {AND} logic},
  year         = {2023},
  issn         = {1745-2481},
  pages        = {126--131},
  doi          = {10.1038/s41567-022-01813-7},
  month        = nov,
  publisher    = {Nature Publishing Group},
  url          = {https://arxiv.org/abs/2112.14922},
  volume       = {19},
}

@Article{Corcoles2011,
  author       = {Antonio D. C\'{o}rcoles and Jerry M. Chow and Jay M. Gambetta and Chad Rigetti and J. R. Rozen and George A. Keefe and Mary Beth Rothwell and Mark B. Ketchen and M. Steffen},
  creationdate = {2012-01-22},
  journal      = {Appl. Phys. Lett.},
  title        = {Protecting superconducting qubits from radiation},
  year         = {2011},
  number       = {18},
  pages        = {181906},
  volume       = {99},
  doi          = {10.1063/1.3658630},
  eid          = {181906},
  numpages     = {3},
  publisher    = {AIP},
  url          = {http://link.aip.org/link/?APL/99/181906/1},
}

@Article{Dalton2025,
  author       = {Dalton, Kieran and Kn\"orzer, Johannes and Hoehne, Finn and Song, Yongxin and Flasby, Alexander and Colao Zanuz, Dante and Bahrami Panah, Mohsen and Besedin, Ilya and Besse, Jean-Claude and Wallraff, Andreas},
  creationdate = {2025-12-17},
  date         = {2025-12-17},
  journal      = {PRX Quantum},
  title        = {Resource-Efficient Cross-Platform Verification with Modular Superconducting Devices},
  year         = {2025},
  arxiv        = {https://arxiv.org/abs/2507.15302},
  pages        = {040365},
  volume       = {6},
  doi          = {10.1103/czph-xpzs},
  issue        = {4},
  month        = {Dec},
  numpages     = {16},
  publisher    = {American Physical Society},
  url          = {https://link.aps.org/doi/10.1103/czph-xpzs},
}

@Article{DiCarlo2009,
  author       = {DiCarlo, L. and Chow, J. M. and Gambetta, J. M. and Bishop, Lev S. and Johnson, B. R. and Schuster, D. I. and Majer, J. and Blais, A. and Frunzio, L. and Girvin, S. M. and Schoelkopf, R. J.},
  creationdate = {2009-07-13},
  journal      = {Nature},
  title        = {Demonstration of two-qubit algorithms with a superconducting quantum processor},
  year         = {2009},
  issn         = {0028-0836},
  number       = {7252},
  pages        = {240--244},
  volume       = {460},
  comment      = {10.1038/nature08121},
  doi          = {10.1038/nature08121},
  month        = {July},
  publisher    = {Macmillan Publishers Limited. All rights reserved},
  url          = {https://doi.org/10.1038/nature08121},
}

@Article{Fallik2026,
  author       = {Fallik, L. and Balamurali, S. and Caglar, A. and Acharya, R. and Van Damme, J. and Ivanov, T. and Massar, S. and Asanovski, R. and Vadiraj, A. M. and Mongillo, M. and Craninckx, J. and Grill, A. and Wan, D. and Poto\v{c}nik, A. and De Greve, K.},
  journal      = {npj Quantum Inf.},
  title        = {{CryoCMOS RF} multiplexer for superconducting qubit control, readout and flux biasing at millikelvin temperatures with picowatt power consumption},
  year         = {2026},
  doi          = {10.1038/s41534-026-01424-7},
  arxiv        = {https://arxiv.org/abs/2603.16608},
  url          = {https://doi.org/10.1038/s41534-026-01424-7},
}

@Article{Field2024,
  author       = {Field, Mark and Chen, Angela Q. and Scharmann, Ben and Sete, Eyob A. and Oruc, Feyza and Vu, Kim and Kosenko, Valentin and Mutus, Joshua Y. and Poletto, Stefano and Bestwick, Andrew},
  creationdate = {2024-06-06T11:44:06},
  journal      = {Phys. Rev. Applied},
  title        = {Modular superconducting-qubit architecture with a multichip tunable coupler},
  year         = {2024},
  issn         = {2331-7019},
  number       = {5},
  pages        = {054063},
  volume       = {21},
  doi          = {10.1103/physrevapplied.21.054063},
  month        = may,
  publisher    = {American Physical Society (APS)},
  url          = {https://doi.org/10.1103/PhysRevApplied.21.054063},
}

@Article{Fowler2012,
  author       = {Fowler, Austin G. and Mariantoni, Matteo and Martinis, John M. and Cleland, Andrew N.},
  creationdate = {2000-01-01},
  journal      = {Phys. Rev. A},
  title        = {Surface codes: Towards practical large-scale quantum computation},
  year         = {2012},
  arxiv        = {http://arxiv.org/abs/1208.0928},
  pages        = {032324},
  volume       = {86},
  doi          = {10.1103/PhysRevA.86.032324},
  issue        = {3},
  month        = {Sep},
  numpages     = {48},
  publisher    = {American Physical Society},
  url          = {https://doi.org/10.1103/PhysRevA.86.032324},
}

@Article{Foxen2018,
  author       = {B Foxen and J Y Mutus and E Lucero and R Graff and A Megrant and Yu Chen and C Quintana and B Burkett and J Kelly and E Jeffrey and Yan Yang and Anthony Yu and K Arya and R Barends and Zijun Chen and B Chiaro and A Dunsworth and A Fowler and C Gidney and M Giustina and T Huang and P Klimov and M Neeley and C Neill and P Roushan and D Sank and A Vainsencher and J Wenner and T C White and John M Martinis},
  creationdate = {2018-02-28},
  journal      = {Quantum Sci. Technol.},
  title        = {Qubit compatible superconducting interconnects},
  year         = {2018},
  number       = {1},
  pages        = {014005},
  volume       = {3},
  url          = {http://stacks.iop.org/2058-9565/3/i=1/a=014005},
}

@Article{Gao2025,
  author       = {Gao, Dongxin and Fan, Daojin and Zha, Chen and Bei, Jiahao and Cai, Guoqing and Cai, Jianbin and Cao, Sirui and Chen, Fusheng and Chen, Jiang and Chen, Kefu and Chen, Xiawei and Chen, Xiqing and Chen, Zhe and Chen, Zhiyuan and Chen, Zihua and Chu, Wenhao and Deng, Hui and Deng, Zhibin and Ding, Pei and Ding, Xun and Ding, Zhuzhengqi and Dong, Shuai and Dong, Yupeng and Fan, Bo and Fu, Yuanhao and Gao, Song and Ge, Lei and Gong, Ming and Gui, Jiacheng and Guo, Cheng and Guo, Shaojun and Guo, Xiaoyang and Han, Lianchen and He, Tan and Hong, Linyin and Hu, Yisen and Huang, He-Liang and Huo, Yong-Heng and Jiang, Tao and Jiang, Zuokai and Jin, Honghong and Leng, Yunxiang and Li, Dayu and Li, Dongdong and Li, Fangyu and Li, Jiaqi and Li, Jinjin and Li, Junyan and Li, Junyun and Li, Na and Li, Shaowei and Li, Wei and Li, Yuhuai and Li, Yuan and Liang, Futian and Liang, Xuelian and Liao, Nanxing and Lin, Jin and Lin, Weiping and Liu, Dailin and Liu, Hongxiu and Liu, Maliang and Liu, Xinyu and Liu, Xuemeng and Liu, Yancheng and Lou, Haoxin and Ma, Yuwei and Meng, Lingxin and Mou, Hao and Nan, Kailiang and Nie, Binghan and Nie, Meijuan and Ning, Jie and Niu, Le and Peng, Wenyi and Qian, Haoran and Rong, Hao and Rong, Tao and Shen, Huiyan and Shen, Qiong and Su, Hong and Su, Feifan and Sun, Chenyin and Sun, Liangchao and Sun, Tianzuo and Sun, Yingxiu and Tan, Yimeng and Tan, Jun and Tang, Longyue and Tu, Wenbing and Wan, Cai and Wang, Jiafei and Wang, Biao and Wang, Chang and Wang, Chen and Wang, Chu and Wang, Jian and Wang, Liangyuan and Wang, Rui and Wang, Shengtao and Wang, Xiaomin and Wang, Xinzhe and Wang, Xunxun and Wang, Yeru and Wei, Zuolin and Wei, Jiazhou and Wu, Dachao and Wu, Gang and Wu, Jin and Wu, Shengjie and Wu, Yulin and Xie, Shiyong and Xin, Lianjie and Xu, Yu and Xue, Chun and Yan, Kai and Yang, Weifeng and Yang, Xinpeng and Yang, Yang and Ye, Yangsen and Ye, Zhenping and Ying, Chong and Yu, Jiale and Yu, Qinjing and Yu, Wenhu and Zeng, Xiangdong and Zhan, Shaoyu and Zhang, Feifei and Zhang, Haibin and Zhang, Kaili and Zhang, Pan and Zhang, Wen and Zhang, Yiming and Zhang, Yongzhuo and Zhang, Lixiang and Zhao, Guming and Zhao, Peng and Zhao, Xianhe and Zhao, Xintao and Zhao, Youwei and Zhao, Zhong and Zheng, Luyuan and Zhou, Fei and Zhou, Liang and Zhou, Na and Zhou, Naibin and Zhou, Shifeng and Zhou, Shuang and Zhou, Zhengxiao and Zhu, Chengjun and Zhu, Qingling and Zou, Guihong and Zou, Haonan and Zhang, Qiang and Lu, Chao-Yang and Peng, Cheng-Zhi and Zhu, Xiaobo and Pan, Jian-Wei},
  creationdate = {2024-03-08},
  journal      = {Phys. Rev. Lett.},
  title        = {Establishing a New Benchmark in Quantum Computational Advantage with 105-qubit Zuchongzhi 3.0 Processor},
  year         = {2025},
  issn         = {1079-7114},
  number       = {9},
  volume       = {134},
  month        = mar,
  publisher    = {American Physical Society (APS)},
  url          = {http://dx.doi.org/10.1103/PhysRevLett.134.090601},
  pages        = {090601},
  doi          = {10.1103/PhysRevLett.134.090601},
}

@Article{Geerlings2013,
  author       = {Geerlings, K. and Leghtas, Z. and Pop, I. M. and Shankar, S. and Frunzio, L. and Schoelkopf, R. J. and Mirrahimi, M. and Devoret, M. H.},
  creationdate = {2013-04-10},
  journal      = {Phys. Rev. Lett.},
  title        = {Demonstrating a Driven Reset Protocol for a Superconducting Qubit},
  year         = {2013},
  arxiv        = {arXiv:1211.0491},
  pages        = {120501},
  volume       = {110},
  doi          = {10.1103/PhysRevLett.110.120501},
  issue        = {12},
  month        = {Mar},
  numpages     = {5},
  publisher    = {American Physical Society},
  url          = {http://link.aps.org/doi/10.1103/PhysRevLett.110.120501},
}

@Article{Gidney2025b,
  author       = {Gidney, C.},
  creationdate = {2025-06-05},
  journal      = {arXiv:2505.15917},
  title        = {How to factor 2048 bit {RSA} integers with less than a million noisy qubits},
  year         = {2025},
  url          = {https://arxiv.org/abs/2505.15917},
}

@Article{Greco2026a,
  author       = {Greco, Angelo and Ballu, Xavier and Giazotto, Francesco and Crippa, Alessandro},
  creationdate = {2026-03-05T11:33:21},
  journal      = {Nat. Commun.},
  title        = {Coherent microwave comb generation via the {Josephson} effect},
  year         = {2026},
  issn         = {2041-1723},
  day          = {20},
  doi          = {10.1038/s41467-026-69652-1},
  month        = {Feb},
  url          = {https://doi.org/10.1038/s41467-026-69652-1},
  volume       = {17},
  pages        = {2972},
}

@Article{Heinsoo2018,
  author       = {Heinsoo, Johannes and Andersen, Christian Kraglund and Remm, Ants and Krinner, Sebastian and Walter, Theodore and Salath\'{e}, Yves and Gasparinetti, Simone and Besse, Jean-Claude and Poto\v{c}nik, Anton and Wallraff, Andreas and Eichler, Christopher},
  creationdate = {2018-01-24},
  date         = {2018-09-21},
  journal      = {Phys. Rev. Applied},
  title        = {Rapid High-fidelity Multiplexed Readout of Superconducting Qubits},
  year         = {2018},
  arxiv        = {https://arxiv.org/abs/1801.07904},
  pages        = {034040},
  volume       = {10},
  doi          = {10.1103/PhysRevApplied.10.034040},
  issue        = {3},
  month        = {Sep},
  numpages     = {14},
  publisher    = {American Physical Society},
  url          = {https://doi.org/10.1103/PhysRevApplied.10.034040},
}

@Article{Hellings2025,
  author        = {Hellings, Christoph and Lacroix, Nathan and Remm, Ants and Boell, Richard and Herrmann, Johannes and Laz\u{a}r, Stefania and Krinner, Sebastian and Swiadek, Fran\c{c}ois and Andersen, Christian Kraglund and Eichler, Christopher and Wallraff, Andreas},
  creationdate  = {2025-11-12},
  date          = {2025-11-07},
  journal       = {Phys. Rev. Research},
  title         = {Calibrating magnetic flux control in superconducting circuits by compensating distortions on timescales from nanoseconds up to tens of microseconds},
  year          = {2025},
  arxiv         = {https://arxiv.org/abs/2503.04610},
  onlinedatadoi = {10.3929/ethz-c-000783499},
  pages         = {043142},
  volume        = {7},
  doi           = {10.1103/1qhb-r4fb},
  issue         = {4},
  month         = {Nov},
  numpages      = {19},
  publisher     = {American Physical Society},
  url           = {https://doi.org/10.1103/1qhb-r4fb},
}

@Article{Hutchings2017,
  author       = {Hutchings, M. D. and Hertzberg, J. B. and Liu, Y. and Bronn, N. T. and Keefe, G. A. and Brink, Markus and Chow, Jerry M. and Plourde, B. L. T.},
  creationdate = {2017-10-18},
  journal      = {Phys. Rev. Applied},
  title        = {Tunable superconducting qubits with flux-independent coherence},
  year         = {2017},
  arxiv        = {1702.02253},
  number       = {4},
  pages        = {044003},
  volume       = {8},
  doi          = {10.1103/PhysRevApplied.8.044003},
  month        = {October},
  url          = {https://link.aps.org/doi/10.1103/PhysRevApplied.8.044003},
  urldate      = {2017-10-18},
}

@Article{Ithier2005,
  author       = {G. Ithier and E. Collin and P. Joyez and P.~J. Meeson and D. Vion and D. Esteve and F. Chiarello and A. Shnirman and Y. Makhlin and J. Schriefl and G. Sch{\"o}n},
  creationdate = {2007-11-02},
  journal      = {Phys. Rev. B},
  title        = {Decoherence in a superconducting quantum bit circuit},
  year         = {2005},
  pages        = {134519},
  volume       = {72},
  doi          = {10.1103/PhysRevB.72.134519},
  url          = {https://doi.org/10.1103/PhysRevB.72.134519},
}

@Article{Jin2015b,
  author       = {Jin, X. Y. and Kamal, A. and Sears, A. P. and Gudmundsen, T. and Hover, D. and Miloshi, J. and Slattery, R. and Yan, F. and Yoder, J. and Orlando, T. P. and Gustavsson, S. and Oliver, W. D.},
  creationdate = {2015-06-17},
  journal      = {Phys. Rev. Lett.},
  title        = {Thermal and Residual Excited-State Population in a {3D} Transmon Qubit},
  year         = {2015},
  arxiv        = {arXiv:1412.2772},
  pages        = {240501},
  volume       = {114},
  doi          = {10.1103/PhysRevLett.114.240501},
  issue        = {24},
  month        = {Jun},
  numpages     = {7},
  publisher    = {American Physical Society},
  url          = {https://link.aps.org/doi/10.1103/PhysRevLett.114.240501},
}

@Article{Johnson2012,
  author       = {Johnson, J. E. and Macklin, C. and Slichter, D. H. and Vijay, R. and Weingarten, E. B. and Clarke, John and Siddiqi, I.},
  creationdate = {2012-08-15},
  journal      = {Phys. Rev. Lett.},
  title        = {Heralded State Preparation in a Superconducting Qubit},
  year         = {2012},
  pages        = {050506},
  volume       = {109},
  doi          = {10.1103/PhysRevLett.109.050506},
  issue        = {5},
  month        = {Aug},
  numpages     = {5},
  publisher    = {American Physical Society},
  url          = {http://link.aps.org/doi/10.1103/PhysRevLett.109.050506},
}

@Article{Jordan2026,
  author       = {Jordan, Caleb and Bernhardt, Jacob and Rahamim, Joseph and Kirichenko, Alex and Bharadwaj, Karthik and Fry-Bouriaux, Louis and Somoroff, Aaron and Porsch, Katie and Tsai, Kan-Ting and Walter, Jason and Weis, Adam and Yu, Meng-Ju and Renzullo, Mario and Javelle, Jerome and Checkley, Chris and Mukhanov, Oleg and Yohannes, Daniel and Vernik, Igor and Han, Shu-Jen},
  creationdate = {2026-03-11T16:57:24},
  journal      = {Nat. Electron.},
  title        = {A quantum computer controlled by superconducting digital electronics at millikelvin temperature},
  year         = {2026},
  issn         = {2520-1131},
  day          = {10},
  doi          = {10.1038/s41928-026-01576-6},
  month        = {Mar},
  url          = {https://doi.org/10.1038/s41928-026-01576-6},
  volume       = {9},
  pages        = {287--294},
}

@Article{Kalra2016a,
  author       = {Kalra, R. and Laucht, A. and Dehollain, J. P. and Bar, D. and Freer, S. and Simmons, S. and Muhonen, J. T. and Morello, A.},
  creationdate = {2016-07-28},
  journal      = {Rev. Sci. Instrum.},
  title        = {Vibration-induced electrical noise in a cryogen-free dilution refrigerator: characterization, mitigation, and impact on qubit coherence},
  year         = {2016},
  arxiv        = {http://arxiv.org/abs/1603.03146},
  doi          = {10.1063/1.4959153},
  url          = {http://scitation.aip.org/content/aip/journal/rsi/87/7/10.1063/1.4959153},
  volume       = {87},
  pages        = {073905},
}

@Article{Karamlou2024,
  author       = {Karamlou, Amir H. and Rosen, Ilan T. and Muschinske, Sarah E. and Barrett, Cora N. and Di Paolo, Agustin and Ding, Leon and Harrington, Patrick M. and Hays, Max and Das, Rabindra and Kim, David K. and Niedzielski, Bethany M. and Schuldt, Meghan and Serniak, Kyle and Schwartz, Mollie E. and Yoder, Jonilyn L. and Gustavsson, Simon and Yanay, Yariv and Grover, Jeffrey A. and Oliver, William D.},
  creationdate = {2024-05-23},
  journal      = {Nature},
  title        = {Probing entanglement in a {2D} hard-core {Bose--Hubbard} lattice},
  year         = {2024},
  issn         = {1476-4687},
  number       = {8012},
  pages        = {561--566},
  volume       = {629},
  doi          = {10.1038/s41586-024-07325-z},
  month        = {Apr},
  publisher    = {Springer Science and Business Media LLC},
  url          = {http://dx.doi.org/10.1038/s41586-024-07325-z},
}

@Article{Klimov2018,
  author       = {Klimov, P. V. and Kelly, J. and Chen, Z. and Neeley, M. and Megrant, A. and Burkett, B. and Barends, R. and Arya, K. and Chiaro, B. and Chen, Yu and Dunsworth, A. and Fowler, A. and Foxen, B. and Gidney, C. and Giustina, M. and Graff, R. and Huang, T. and Jeffrey, E. and Lucero, Erik and Mutus, J. Y. and Naaman, O. and Neill, C. and Quintana, C. and Roushan, P. and Sank, Daniel and Vainsencher, A. and Wenner, J. and White, T. C. and Boixo, S. and Babbush, R. and Smelyanskiy, V. N. and Neven, H. and Martinis, John M.},
  creationdate = {2018-09-05},
  journal      = {Phys. Rev. Lett.},
  title        = {Fluctuations of Energy-Relaxation Times in Superconducting Qubits},
  year         = {2018},
  pages        = {090502},
  volume       = {121},
  doi          = {10.1103/PhysRevLett.121.090502},
  issue        = {9},
  month        = {Aug},
  numpages     = {5},
  publisher    = {American Physical Society},
  url          = {https://link.aps.org/doi/10.1103/PhysRevLett.121.090502},
}

@Article{Knill2008,
  author       = {Knill, E. and Leibfried, D. and Reichle, R. and Britton, J. and Blakestad, R. B. and Jost, J. D. and Langer, C. and Ozeri, R. and Seidelin, S. and Wineland, D. J.},
  creationdate = {2013-05-31},
  journal      = {Phys. Rev. A},
  title        = {Randomized benchmarking of quantum gates},
  year         = {2008},
  pages        = {012307},
  volume       = {77},
  doi          = {10.1103/PhysRevA.77.012307},
  issue        = {1},
  month        = {Jan},
  numpages     = {7},
  publisher    = {American Physical Society},
  url          = {http://link.aps.org/doi/10.1103/PhysRevA.77.012307},
}

@Article{Koch2007,
  author       = {Koch, J. and Yu, T. M. and Gambetta, J. and Houck, A. A. and Schuster,D. I. and Majer, J. and Blais, A. and Devoret, M. H. and Girvin, S. M. and Schoelkopf, R. J.},
  creationdate = {2000-01-01},
  journal      = {Phys. Rev. A},
  title        = {Charge-insensitive qubit design derived from the {Cooper} pair box},
  year         = {2007},
  arxiv        = {arXiv:cond-mat/0703002},
  number       = {4},
  pages        = {042319},
  volume       = {76},
  doi          = {10.1103/PhysRevA.76.042319},
  eid          = {042319},
  publisher    = {APS},
  url          = {https://doi.org/10.1103/PhysRevA.76.042319},
}

@Article{Kosen2022,
  author       = {Sandoko Kosen and Hang-Xi Li and Marcus Rommel and Daryoush Shiri and Christopher Warren and Leif Gr\"{o}nberg and Jaakko Salonen and Tahereh Abad and Janka Bizn\'{a}rov\'{a} and Marco Caputo and Liangyu Chen and Kestutis Grigoras and G\"{o}ran Johansson and Anton Frisk Kockum and Christian Kri\v{z}an and Daniel P\'{e}rez Lozano and Graham J. Norris and Amr Osman and Jorge Fern\'{a}ndez-Pend\'{a}s and Alberto Ronzani and Anita Fadavi Roudsari and Slawomir Simbierowicz and Giovanna Tancredi and Andreas Wallraff and Christopher Eichler and Joonas Govenius and Jonas Bylander},
  creationdate = {2022-06-14},
  date         = {2022-06-09},
  journal      = {Quantum Sci. Technol.},
  title        = {Building blocks of a flip-chip integrated superconducting quantum processor},
  year         = {2022},
  arxiv        = {https://arxiv.org/abs/2112.02717},
  number       = {3},
  pages        = {035018},
  volume       = {7},
  doi          = {10.1088/2058-9565/ac734b},
  url          = {https://doi.org/10.1088/2058-9565/ac734b},
}

@Article{Kosen2024,
  author       = {Kosen, Sandoko and Li, Hang-Xi and Rommel, Marcus and Rehammar, Robert and Caputo, Marco and Gr\"onberg, Leif and Fern\'andez-Pend\'as, Jorge and Kockum, Anton Frisk and Bizn\'arov\'a, Janka and Chen, Liangyu and Kri\ifmmode \check{z}\else \v{z}\fi{}an, Christian and Nylander, Andreas and Osman, Amr and Roudsari, Anita Fadavi and Shiri, Daryoush and Tancredi, Giovanna and Govenius, Joonas and Bylander, Jonas},
  creationdate = {2024-09-18T17:29:02},
  journal      = {PRX Quantum},
  title        = {Signal Crosstalk in a Flip-Chip Quantum Processor},
  year         = {2024},
  pages        = {030350},
  volume       = {5},
  doi          = {10.1103/PRXQuantum.5.030350},
  issue        = {3},
  month        = {Sep},
  numpages     = {21},
  publisher    = {American Physical Society},
  url          = {https://link.aps.org/doi/10.1103/PRXQuantum.5.030350},
}

@Article{Krantz2019,
  author       = {Krantz, P. and Kjaergaard, M. and Yan, F. and Orlando, T. P. and Gustavsson, S. and Oliver, W. D.},
  creationdate = {2019-04-18},
  journal      = {Appl. Phys. Rev.},
  title        = {A Quantum Engineer's Guide to Superconducting Qubits},
  year         = {2019},
  arxiv        = {https://arxiv.org/abs/1904.06560},
  pages        = {021318},
  volume       = {6},
  doi          = {10.1063/1.5089550},
  url          = {https://doi.org/10.1063/1.5089550},
}

@Article{Krinner2019,
  author       = {Krinner, S. and Storz, S. and Kurpiers, P. and Magnard, P. and Heinsoo, J. and Keller, R. and L{\"u}tolf, J. and Eichler, C. and Wallraff, A.},
  creationdate = {2019-05-29},
  date         = {2019-05-28},
  journal      = {EPJ Quantum Technol.},
  title        = {Engineering cryogenic setups for 100-qubit scale superconducting circuit systems},
  year         = {2019},
  arxiv        = {https://arxiv.org/abs/1806.07862},
  issn         = {2196-0763},
  number       = {1},
  pages        = {2},
  volume       = {6},
  day          = {28},
  doi          = {10.1140/epjqt/s40507-019-0072-0},
  month        = {May},
  url          = {https://doi.org/10.1140/epjqt/s40507-019-0072-0},
}

@Article{Krinner2022,
  author        = {Sebastian Krinner and Nathan Lacroix and Ants Remm and Agustin {Di Paolo} and Elie Genois and Catherine Leroux and Christoph Hellings and Stefania Laz\u{a}r and Francois Swiadek and Johannes Herrmann and Graham J. Norris and Christian Kraglund Andersen and Markus M\"{u}ller and Alexandre Blais and Christopher Eichler and Andreas Wallraff},
  creationdate  = {2022-06-01},
  date          = {2022-05-25},
  journal       = {Nature},
  title         = {Realizing repeated quantum error correction in a distance-three surface code},
  year          = {2022},
  arxiv         = {https://arxiv.org/abs/2112.03708},
  number        = {7911},
  onlinedatadoi = {10.3929/ethz-b-000558152},
  pages         = {669--674},
  volume        = {605},
  doi           = {10.1038/s41586-022-04566-8},
  month         = may,
  publisher     = {Springer Science and Business Media {LLC}},
  url           = {https://doi.org/10.1038/s41586-022-04566-8},
}

@Article{Kulikov2020,
  author       = {Kulikov, Anatoly and Navarathna, Rohit and Fedorov, Arkady},
  creationdate = {2020-06-18},
  journal      = {Phys. Rev. Lett.},
  title        = {Measuring Effective Temperatures of Qubits Using Correlations},
  year         = {2020},
  pages        = {240501},
  volume       = {124},
  doi          = {10.1103/PhysRevLett.124.240501},
  issue        = {24},
  month        = {Jun},
  numpages     = {5},
  publisher    = {American Physical Society},
  url          = {https://link.aps.org/doi/10.1103/PhysRevLett.124.240501},
}

@Article{Lazar2023,
  author       = {Laz\u{a}r, S. and Ficheux, Q. and Herrmann, J. and Remm, A. and Lacroix, N. and Hellings, C. and Swiadek, F. and Zanuz, D. C. and Norris, G. J. and Panah, M. B. and Flasby, A. and Kerschbaum, M. and Besse, J. and Eichler, C. and Wallraff, A.},
  creationdate = {2023-08-16},
  date         = {2023-08-15},
  journal      = {Phys. Rev. Applied},
  title        = {Calibration of Drive Nonlinearity for Arbitrary-Angle Single-Qubit Gates Using Error Amplification},
  year         = {2023},
  arxiv        = {https://arxiv.org/abs/2212.01077},
  pages        = {024036},
  volume       = {20},
  doi          = {10.1103/PhysRevApplied.20.024036},
  issue        = {2},
  month        = {Aug},
  numpages     = {12},
  publisher    = {American Physical Society},
  url          = {https://doi.org/10.1103/PhysRevApplied.20.024036},
}

@Article{Lecocq2021a,
  author       = {Lecocq, F. and Quinlan, F. and Cicak, K. and Aumentado, J. and Diddams, S. A. and Teufel, J. D.},
  creationdate = {2021-03-31},
  journal      = {Nature},
  title        = {Control and readout of a superconducting qubit using a photonic link},
  year         = {2021},
  arxiv        = {https://arxiv.org/abs/2009.01167},
  issn         = {1476-4687},
  number       = {7851},
  pages        = {575--579},
  volume       = {591},
  doi          = {10.1038/s41586-021-03268-x},
  refid        = {Lecocq2021},
  url          = {https://doi.org/10.1038/s41586-021-03268-x},
}

@Article{Li2026n,
  author       = {Li, Y.-H. and Fan, D. and Li, N. and Chen, F. and Li, S. and Li, D.-D. and Xu, Y. and Lin, J. and Gong, M. and Huang, H.-L. and Deng, H. and Wu, Y. and Qian, H. and Guo, S. and Liang, F. and Zhu, X. and Peng, C.-Z. and Pan, J.-W.},
  journal      = {Phys. Rev. A},
  title        = {High-fidelity control of superconducting qubits with an optically transmitted signal},
  year         = {2026},
  pages        = {032427},
  volume       = {114},
  doi          = {10.1103/m1wg-synr},
  arxiv        = {https://arxiv.org/abs/2608.19602},
  url          = {https://doi.org/10.1103/m1wg-synr},
}

@Article{Li2026y,
  author       = {Li, D. and Zhou, N. and Chen, Z. and Chen, Z. and Xu, Y. and Li, Y. and Fan, D. and Chu, W. and Chen, X. and Deng, H. and Gui, J. and Hong, L. and Fan, B. and Lin, W. and Zou, H. and Lou, H. and Zhao, X. and Cao, S. and Chong, Y. and Zhu, Q. and Wang, C. and Hu, Y. and Zhang, K. and Su, F. and Zhang, H. and Yin, J. and Du, Y. and Jiang, Y. and Luo, H. and Yang, W. and Wang, J. and Lin, J. and Liang, F. and Rong, H. and Yan, K. and Gong, M. and Li, J. and Liu, M. and Peng, C. and Li, S. and Zhu, X. and Pan, J.},
  creationdate = {2026-10-27},
  journal      = {arXiv:2610.35227},
  title        = {A Control Line Multiplexing Framework for Scalable Quantum Computing},
  year         = {2026},
  url          = {https://arxiv.org/abs/2610.35227},
}

@Article{Liao2026c,
  author       = {Liao, X. and Li, Y. and Huai, S. and Pan, S. and Zhang, Z. and Zong, Z. and Bu, K. and Ye, Y. and Zheng, W. and Tan, X. and Yu, Y. and Yang, X. and Cai, T. and Zhang, S.},
  creationdate = {2026-08-20},
  journal      = {arXiv:2608.13627},
  title        = {A scalable edge-pass {Purcell} filter for high-fidelity readout of superconducting qubits},
  year         = {2026},
  url          = {https://arxiv.org/abs/2608.13627},
}

@Article{Luo2026a,
  author       = {Luo, Z. and Richard, L. and Tsitsilin, I. and Bhattacharjee, A. and Schneider, C. M. F. and Filipp, S. and Hagelauer, A.},
  creationdate = {2026-03-25},
  journal      = {IEEE Trans. Microw. Theory Tech.},
  title        = {A Compact Broadband {Purcell} Filter for Superconducting Quantum Circuits in a {3D} Flip-Chip Architecture},
  year         = {2026},
  arxiv        = {https://arxiv.org/abs/2603.16693},
  number       = {8},
  pages        = {7463--7475},
  volume       = {74},
  doi          = {10.1109/TMTT.2026.3705158},
  month        = {Aug},
  publisher    = {IEEE},
  url          = {https://doi.org/10.1109/TMTT.2026.3705158},
}

@Article{Macklin2015,
  author       = {Macklin, C. and O'Brien, K. and Hover, D. and Schwartz, M. E. and Bolkhovsky, V. and Zhang, X. and Oliver, W. D. and Siddiqi, I.},
  creationdate = {2015-10-20},
  journal      = {Science},
  title        = {A near-quantum-limited {Josephson} traveling-wave parametric amplifier},
  year         = {2015},
  number       = {6258},
  pages        = {307--310},
  volume       = {350},
  doi          = {10.1126/science.aaa8525},
  url          = {https://doi.org/10.1126/science.aaa8525},
}

@Article{Magesan2011,
  author       = {Magesan, Easwar and Gambetta, J. M. and Emerson, Joseph},
  creationdate = {2015-02-25},
  journal      = {Phys. Rev. Lett.},
  title        = {Scalable and Robust Randomized Benchmarking of Quantum Processes},
  year         = {2011},
  pages        = {180504},
  volume       = {106},
  doi          = {10.1103/PhysRevLett.106.180504},
  issue        = {18},
  month        = {May},
  numpages     = {4},
  publisher    = {American Physical Society},
  url          = {https://doi.org/10.1103/PhysRevLett.106.180504},
}

@Article{Manenti2021,
  author       = {Riccardo Manenti and Eyob A. Sete and Angela Q. Chen and Shobhan Kulshreshtha and Jen-Hao Yeh and Feyza Oruc and Andrew Bestwick and Mark Field and Keith Jackson and Stefano Poletto},
  creationdate = {2021-10-07},
  date         = {2021-10-04},
  journal      = {Appl. Phys. Lett.},
  title        = {Full control of superconducting qubits with combined on-chip microwave and flux lines},
  year         = {2021},
  pages        = {144001},
  volume       = {119},
  doi          = {10.1063/5.0065517},
}

@Article{Marxer2022,
  author       = {Marxer, Fabian and Vepalainen, Antti and Jolin, Shan W. and Tuorila, Jani and Landra, Alessandro and Ockeloen-Korppi, Caspar and Liu, Wei and Ahonen, Olli and Auer, Adrian and Belzane, Lucien and Bergholm, Ville and Chan, Chun Fai and Chan, Kok Wai and Hiltunen, Tuukka and Hotari, Juho and Hyypp\"a, Eric and Ikonen, Joni and Janzso, David and Koistinen, Miikka and Kotilahti, Janne and Li, Tianyi and Luus, Jyrgen and Papic, Miha and Partanen, Matti and R\"abin\"a, Jukka and Rosti, Jari and Savytskyi, Mykhailo and Sepp\"al\"a, Marko and Sevriuk, Vasilii and Takala, Eelis and Tarasinski, Brian and Thapa, Manish J. and Tosto, Francesca and Vorobeva, Natalia and Yu, Liuqi and Tan, Kuan Yen and Hassel, Juha and Mottonen, Mikko and Heinsoo, Johannes},
  creationdate = {2023-06-14},
  journal      = {PRX Quantum},
  title        = {Long-Distance Transmon Coupler with {CZ}-Gate Fidelity above $99.8\%$},
  year         = {2023},
  number       = {1},
  pages        = {010314},
  volume       = {4},
  doi          = {10.1103/PRXQuantum.4.010314},
  issue        = {1},
  month        = {Feb},
  numpages     = {23},
  publisher    = {American Physical Society},
  url          = {https://doi.org/10.1103/prxquantum.4.010314},
}

@Article{McDermott2014,
  author       = {McDermott, R. and Vavilov, M. G.},
  creationdate = {2014-08-07},
  journal      = {Phys. Rev. Applied},
  title        = {Accurate Qubit Control with Single Flux Quantum Pulses},
  year         = {2014},
  arxiv        = {https://arxiv.org/abs/1408.0390},
  pages        = {014007},
  volume       = {2},
  doi          = {10.1103/PhysRevApplied.2.014007},
  issue        = {1},
  month        = {Jul},
  publisher    = {American Physical Society},
  url          = {https://doi.org/10.1103/PhysRevApplied.2.014007},
}

@Article{McDermott2018,
  author       = {R McDermott and M G Vavilov and B L T Plourde and F K Wilhelm and P J Liebermann and O A Mukhanov and T A Ohki},
  creationdate = {2018-02-28},
  journal      = {Quantum Sci. Technol.},
  title        = {Quantum–classical interface based on single flux quantum digital logic},
  year         = {2018},
  number       = {2},
  pages        = {024004},
  volume       = {3},
  url          = {http://stacks.iop.org/2058-9565/3/i=2/a=024004},
}

@Article{Mitarai2026,
  author       = {Mitarai, Haruki and Tadokoro, Yukihiro and Tanaka, Hiroya},
  creationdate = {2026-04-09},
  journal      = {Phys. Rev. Applied},
  title        = {Orthogonal frequency-division multiplexing for simultaneous gate operations on multiple qubits via a shared control line},
  year         = {2026},
  issn         = {2331-7019},
  number       = {4},
  volume       = {25},
  doi          = {10.1103/fmqf-w6ht},
  month        = apr,
  publisher    = {American Physical Society (APS)},
  url          = {https://doi.org/10.1103/fmqf-w6ht},
  pages        = {044007},
}

@Article{Monarkha2024,
  author       = {Monarkha, V. Y. and Simbierowicz, S. and Borrelli, M. and van Gulik, R. and Drobotun, N. and Kuitenbrouwer, D. and Bouman, D. and Datta, D. and Eskelinen, P. and Mannila, E. and Kaikkonen, J. and Vesterinen, V. and Govenius, J. and Lake, R. E.},
  creationdate = {2024-07-10T13:01:07},
  journal      = {Appl. Phys. Lett.},
  title        = {{Equivalence of flexible stripline and coaxial cables for superconducting qubit control and readout pulses}},
  year         = {2024},
  issn         = {0003-6951},
  number       = {22},
  pages        = {224001},
  volume       = {124},
  doi          = {10.1063/5.0203101},
  month        = {05},
  url          = {https://doi.org/10.1063/5.0203101},
}

@Article{Motzoi2009,
  author       = {F. Motzoi and J. M. Gambetta and P. Rebentrost and F. K. Wilhelm},
  creationdate = {2009-10-28},
  journal      = {Phys. Rev. Lett.},
  title        = {Simple Pulses for Elimination of Leakage in Weakly Nonlinear Qubits},
  year         = {2009},
  number       = {11},
  pages        = {110501},
  volume       = {103},
  doi          = {10.1103/PhysRevLett.103.110501},
  eid          = {110501},
  numpages     = {4},
  publisher    = {APS},
  url          = {https://doi.org/10.1103/PhysRevLett.103.110501},
}

@Article{Negirneac2021,
  author       = {Negirneac, V. and Ali, H. and Muthusubramanian, N. and Battistel, F. and Sagastizabal, R. and Moreira, M. S. and Marques, J. F. and Vlothuizen, W. J. and Beekman, M. and Zachariadis, C. and Haider, N. and Bruno, A. and DiCarlo, L.},
  creationdate = {2021-06-09},
  date         = {2021-06-04},
  journal      = {Phys. Rev. Lett.},
  title        = {High-Fidelity Controlled-${Z}$ Gate with Maximal Intermediate Leakage Operating at the Speed Limit in a Superconducting Quantum Processor},
  year         = {2021},
  pages        = {220502},
  volume       = {126},
  doi          = {10.1103/PhysRevLett.126.220502},
  issue        = {22},
  month        = {Jun},
  numpages     = {6},
  publisher    = {American Physical Society},
  url          = {https://doi.org/10.1103/PhysRevLett.126.220502},
}

@Article{Niu2024a,
  author       = {Niu, Zhengqi and Gao, Wanpeng and He, Xiaoliang and Wang, Yifan and Wang, Zhen and Lin, Zhi-Rong},
  creationdate = {2024-07-10T13:02:45},
  journal      = {Appl. Phys. Lett.},
  title        = {{DC flux crosstalk reduction with dual flux line}},
  year         = {2024},
  issn         = {0003-6951},
  number       = {25},
  pages        = {254002},
  volume       = {124},
  doi          = {10.1063/5.0208859},
  month        = {06},
  url          = {https://doi.org/10.1063/5.0208859},
}

@Article{Norris2024,
  author        = {Norris, Graham J. and Michaud, Laurent and Pahl, David and Kerschbaum, Michael and Eichler, Christopher and Besse, Jean-Claude and Wallraff, Andreas},
  creationdate  = {2024-01-17},
  date          = {2024-01-11},
  journal       = {EPJ Quantum Technol.},
  title         = {Improved parameter targeting in {3D}-integrated superconducting circuits through a polymer spacer process},
  year          = {2024},
  arxiv         = {https://arxiv.org/abs/2307.00046},
  onlinedatadoi = {10.3929/ethz-b-000653145},
  pages         = {5},
  volume        = {11},
  doi           = {10.1140/epjqt/s40507-023-00213-x},
  url           = {https://doi.org/10.1140/epjqt/s40507-023-00213-x},
}

@Article{Norris2026,
  author       = {Norris, Graham J. and Dalton, Kieran and Colao Zanuz, Dante and Rommens, Alexander and Flasby, Alexander and Bahrami Panah, Mohsen and Swiadek, Fran{\c{c}}ois and Scarato, Colin and Hellings, Christoph and Besse, Jean-Claude and Wallraff, Andreas},
  creationdate = {2026-02-19T12:59:10},
  journal      = {EPJ Quantum Technol.},
  title        = {Performance characterization of a multi-module quantum processor with static inter-chip couplers},
  year         = {2026},
  issn         = {2196-0763},
  number       = {1},
  pages        = {29},
  volume       = {13},
  day          = {11},
  doi          = {10.1140/epjqt/s40507-026-00469-z},
  url          = {https://doi.org/10.1140/epjqt/s40507-026-00469-z},
}

@Article{Pan2025,
  author       = {Pan, X. and Ma, C. and Wang, J. and Zhu, Z. and Li, L. and Chen, J. and Yang, Y. and Zhou, Y. and Zou, J. and Xu, X. and Wang, W. and Chen, B. and Yu, H. and Zou, C. and Sun, L.},
  creationdate = {2026-01-13},
  journal      = {arXiv:2512.21199},
  title        = {All-optical control and multiplexed readout of multiple superconducting qubits},
  year         = {2025},
  url          = {https://arxiv.org/abs/2512.21199},
}

@Article{Park2023a,
  author       = {Park, Seong Hyeon and Choi, Gahyun and Kim, Gyunghun and Jo, Jaehyeong and Lee, Bumsung and Kim, Geonyoung and Park, Kibog and Lee, Yong-Ho and Hahn, Seungyong},
  creationdate = {2023-10-26T11:55:24},
  journal      = {Appl. Phys. Lett.},
  title        = {Characterization of broadband {Purcell} filters with compact footprint for fast multiplexed superconducting qubit readout},
  year         = {2024},
  issn         = {0003-6951},
  number       = {4},
  pages        = {044003},
  volume       = {124},
  doi          = {10.1063/5.0182642},
  month        = {01},
  url          = {https://doi.org/10.1063/5.0182642},
}

@Article{Plourde2005,
  author       = {Plourde, B. L. T. and Robertson, T. L. and Reichardt, P. A. and Hime, T. and Linzen, S. and Wu, C. E. and Clarke, J.},
  creationdate = {2008-02-25},
  journal      = {Phys. Rev. B},
  title        = {Flux qubits and readout device with two independent flux lines},
  year         = {2005},
  number       = {6},
  pages        = {060506},
  volume       = {72},
  di           = {ARTN 060506},
  doi          = {10.1103/PhysRevB.72.060506},
  month        = {Aug},
  sn           = {1098-0121},
  url          = {https://link.aps.org/doi/10.1103/PhysRevB.72.060506},
  ut           = {ISI:000231564400022},
}

@Article{Potocnik2021,
  author       = {Poto\v{c}nik, A. and Brebels, S. and Verjauw, J. and Acharya, R. and Grill, A. and Wan, D. and Mongillo, M. and Li, R. and Ivanov, T. and Van Winckel, S. and Mohiyaddin, F. A. and Govoreanu, B. and Craninckx, J. and Radu, I. P.},
  creationdate = {2021-11-24},
  journal      = {Quantum Sci. Technol.},
  title        = {Millikelvin temperature cryo-{CMOS} multiplexer for scalable quantum device characterisation},
  year         = {2022},
  doi          = {10.1088/2058-9565/ac29a1},
  publisher    = {IOP Publishing},
  volume       = {7},
  pages        = {015004},
  url          = {https://doi.org/10.1088/2058-9565/ac29a1},
}

@Book{Pozar2012,
  author       = {Pozar, D. M.},
  creationdate = {2016-04-10},
  publisher    = {Wiley \& Sons, Inc.},
  title        = {Microwave Engineering},
  year         = {2012},
  edition      = {4th},
  isbn         = {978-0-470-63155-3},
  address      = {New Jersey, USA},
}

@Article{Preskill2025,
  author       = {Preskill, J.},
  creationdate = {2025-03-03},
  journal      = {ACM Trans. Quantum Comput.},
  title        = {Beyond {NISQ}: The Megaquop Machine},
  year         = {2025},
  arxiv        = {https://arxiv.org/abs/2502.17368},
  number       = {3},
  pages        = {1--7},
  volume       = {6},
  doi          = {10.1145/3723153},
  month        = {Apr},
  publisher    = {Association for Computing Machinery},
  url          = {https://doi.org/10.1145/3723153},
}

@Article{Qiu2022a,
  author       = {Qiu, L. and Sahu, R. and Hease, W. and Arnold, G. and Fink, J. M.},
  creationdate = {2022-10-26T00:00:14},
  journal      = {Nat. Commun.},
  title        = {Coherent optical control of a superconducting microwave cavity via electro-optical dynamical back-action},
  year         = {2023},
  arxiv        = {https://arxiv.org/abs/2210.12443},
  pages        = {3784},
  volume       = {14},
  doi          = {10.1038/s41467-023-39493-3},
  month        = {Jun},
  publisher    = {Nature Publishing Group},
  url          = {https://doi.org/10.1038/s41467-023-39493-3},
}

@Article{Reilly2015,
  author       = {Reilly, David J.},
  creationdate = {2017-07-24},
  journal      = {npj Quantum Inf.},
  title        = {Engineering the quantum-classical interface of solid-state qubits},
  year         = {2015},
  pages        = {15011},
  volume       = {1},
  month        = {October},
  url          = {http://dx.doi.org/10.1038/npjqi.2015.11},
}

@Article{Richter2026a,
  author       = {Richter, Marvin and Strandberg, Ingrid and Gasparinetti, Simone and Kockum, Anton Frisk},
  creationdate = {2026-04-16T10:34:32},
  journal      = {PRX Quantum},
  title        = {Overhead in quantum circuits with time-multiplexed qubit control},
  year         = {2026},
  arxiv        = {2508.20752},
  number       = {2},
  pages        = {020308},
  volume       = {7},
  doi          = {10.1103/82cj-lfzy},
  month        = apr,
  publisher    = {American Physical Society},
  url          = {https://link.aps.org/doi/10.1103/82cj-lfzy},
  urldate      = {2026-04-16},
}

@Article{Riste2012b,
  author       = {Rist\`e, D. and Bultink, C. C. and Lehnert, K. W. and DiCarlo, L.},
  creationdate = {2012-07-25},
  journal      = {Phys. Rev. Lett.},
  title        = {Feedback Control of a Solid-State Qubit Using High-Fidelity Projective Measurement},
  year         = {2012},
  pages        = {240502},
  volume       = {109},
  doi          = {10.1103/PhysRevLett.109.240502},
  issue        = {24},
  month        = {Dec},
  numpages     = {5},
  publisher    = {American Physical Society},
  url          = {https://doi.org/10.1103/PhysRevLett.109.240502},
}

@Article{Rol2019,
  author       = {Rol, M. A. and Battistel, F. and Malinowski, F. K. and Bultink, C. C. and Tarasinski, B. M. and Vollmer, R. and Haider, N. and Muthusubramanian, N. and Bruno, A. and Terhal, B. M. and DiCarlo, L.},
  creationdate = {2019-09-25},
  journal      = {Phys. Rev. Lett.},
  title        = {Fast, High-Fidelity Conditional-Phase Gate Exploiting Leakage Interference in Weakly Anharmonic Superconducting Qubits},
  year         = {2019},
  arxiv        = {https://arxiv.org/abs/1903.02492},
  pages        = {120502},
  volume       = {123},
  doi          = {10.1103/PhysRevLett.123.120502},
  issue        = {12},
  month        = {Sep},
  numpages     = {6},
  publisher    = {American Physical Society},
  url          = {https://doi.org/10.1103/PhysRevLett.123.120502},
}

@Article{Rol2020,
  author       = {Rol, M. A. and Ciorciaro, L. and Malinowski, F. K. and Tarasinski, B. M. and Sagastizabal, R. E. and Bultink, C. C. and Salathe, Y. and Haandbaek, N. and Sedivy, J. and DiCarlo, L.},
  creationdate = {2020-02-06},
  journal      = {Appl. Phys. Lett.},
  title        = {Time-domain characterization and correction of on-chip distortion of control pulses in a quantum processor},
  year         = {2020},
  number       = {5},
  pages        = {054001},
  volume       = {116},
  doi          = {10.1063/1.5133894},
  url          = {https://doi.org/10.1063/1.5133894},
}

@Article{Rosenberg2017,
  author       = {Rosenberg, D. and Kim, D. and Das, R. and Yost, D. and Gustavsson, S. and Hover, D. and Krantz, P. and Melville, A. and Racz, L. and Samach, G. O. and Weber, S. J. and Yan, F. and Yoder, J. and Kerman, A. J. and Oliver, W. D.},
  creationdate = {2018-09-14},
  journal      = {npj Quantum Inf.},
  title        = {{3D} integrated superconducting qubits},
  year         = {2017},
  number       = {1},
  pages        = {42},
  volume       = {3},
  publisher    = {Nature Publishing Group},
  url          = {https://www.nature.com/articles/s41534-017-0044-0},
  doi          = {10.1038/s41534-017-0044-0},
}

@Article{Sah2024,
  author       = {Sah, Aashish and Kundu, Suman and Suominen, Heikki and Chen, Qiming and M{\"o}tt{\"o}nen, Mikko},
  creationdate = {2024-02-29T11:16:59},
  journal      = {Commun. Phys.},
  title        = {Decay-protected superconducting qubit with fast control enabled by integrated on-chip filters},
  year         = {2024},
  issn         = {2399-3650},
  number       = {1},
  pages        = {227},
  volume       = {7},
  day          = {12},
  doi          = {10.1038/s42005-024-01733-3},
  month        = {Jul},
  url          = {https://doi.org/10.1038/s42005-024-01733-3},
}

@Article{Schloer2019,
  author       = {Schl\"or, Steffen and Lisenfeld, J\"urgen and M\"uller, Clemens and Bilmes, Alexander and Schneider, Andre and Pappas, David P. and Ustinov, Alexey V. and Weides, Martin},
  creationdate = {2019-11-14},
  journal      = {Phys. Rev. Lett.},
  title        = {Correlating Decoherence in Transmon Qubits: Low Frequency Noise by Single Fluctuators},
  year         = {2019},
  pages        = {190502},
  volume       = {123},
  doi          = {10.1103/PhysRevLett.123.190502},
  issue        = {19},
  month        = {Nov},
  numpages     = {6},
  publisher    = {American Physical Society},
  url          = {https://link.aps.org/doi/10.1103/PhysRevLett.123.190502},
}

@Article{Sendelbach2008,
  author       = {Sendelbach, S. and Hover, D. and Kittel, A. and Muck, M. and Martinis, John M. and McDermott, R.},
  creationdate = {2009-07-10},
  journal      = {Phys. Rev. Lett.},
  title        = {Magnetism in {SQUIDs} at Millikelvin Temperatures},
  year         = {2008},
  number       = {22},
  pages        = {227006},
  volume       = {100},
  month        = {June},
  publisher    = {APS},
  url          = {https://doi.org/10.1103/PhysRevLett.100.227006},
  doi          = {10.1103/PhysRevLett.100.227006},
}

@Article{Serniak2018,
  author       = {Serniak, K. and Hays, M. and de Lange, G. and Diamond, S. and Shankar, S. and Burkhart, L. D. and Frunzio, L. and Houzet, M. and Devoret, M. H.},
  creationdate = {2018-03-29},
  journal      = {Phys. Rev. Lett.},
  title        = {Hot Nonequilibrium Quasiparticles in Transmon Qubits},
  year         = {2018},
  arxiv        = {https://arxiv.org/abs/1803.00476},
  pages        = {157701},
  volume       = {121},
  doi          = {10.1103/PhysRevLett.121.157701},
  issue        = {15},
  month        = {Oct},
  numpages     = {6},
  publisher    = {American Physical Society},
  url          = {https://doi.org/10.1103/PhysRevLett.121.157701},
}

@Article{Shi2023a,
  author        = {Pan Shi and Jiahao Yuan and Fei Yan and Haifeng Yu},
  creationdate  = {2026-04-01},
  title         = {Multiplexed control scheme for scalable quantum information processing with superconducting qubits},
  year          = {2023},
  url           = {https://arxiv.org/abs/2312.06911},
  journal      = {arXiv:2312.06911},
}

@Article{Smitham2025,
  author       = {Smitham, B. M. and Martinez, J. G. C. and Chiu, C. S. and Houck, A. A.},
  creationdate = {2025-03-27},
  journal      = {arXiv:2503.10750},
  title        = {Sub-resonant wideband superconducting {Purcell} filters},
  year         = {2025},
  url          = {https://arxiv.org/abs/2503.10750},
}

@Article{Song2026e,
  author       = {Song, Y. and Hagmann, D. and Dalton, K. and Henrich, F. and Wagner, F. and Bahrami Panah, M. and Pechal, M. and Wallraff, A.},
  journal      = {Phys. Rev. Applied},
  title        = {Microwave crosstalk in planar superconducting quantum devices},
  year         = {2026},
  pages        = {064018},
  volume       = {26},
  doi          = {10.1103/fdd3-sqxm},
  arxiv        = {https://arxiv.org/abs/2606.02440},
  url          = {https://doi.org/10.1103/fdd3-sqxm},
}
\end{document}